\documentclass[fleqn,10pt]{wlscirep}
\usepackage{geometry}



\usepackage[normalem]{ulem}
\usepackage[switch]{lineno}
\usepackage{graphicx}
\usepackage{multirow}
\usepackage{amsmath,amssymb,amsfonts}
\usepackage{amsthm}
\usepackage{mathrsfs}
\usepackage[title]{appendix}
\usepackage{xcolor}
\usepackage{textcomp}
\usepackage{manyfoot}
\usepackage{booktabs}
\usepackage{algorithm}
\usepackage{algorithmicx}
\usepackage{algpseudocode}
\usepackage{listings}
\usepackage{enumitem}
\usepackage{subcaption}
\usepackage{csquotes}
\usepackage{pdfpages}
\usepackage[
  backend=biber,
  style=nature,
  citestyle=numeric,
  sorting=none,
  maxcitenames=2
]{biblatex}
\AtBeginDocument{\let\cite\supercite}
\AtBeginBibliography{\scriptsize}
\usepackage{cleveref}

\begin{document}
\title{\vspace{.2cm} Intermittency of turbulent inflow persists in short-lived wind turbine load extremes}

\author[1]{Jan Friedrich\thanks{Corresponding author: \href{mailto:jan.friedrich@uni-oldenburg.de}{jan.friedrich@uni-oldenburg.de}}}
\author[1]{Janka Lengyel}
\author[2,3]{Abdul Syed}
\author[3]{Jakob Mann}

\affil[1]{Carl von Ossietzky Universit\"at Oldenburg, School of Mathematics and Science,
  Institute of Physics, ForWind -- Center for Wind Energy Research, 26129 Oldenburg, Germany}
\affil[2]{Department of Mechanical Engineering, Clemson University, Clemson, SC 29634, USA}
\affil[3]{DTU Wind and Energy Systems, Technical University of Denmark, Ris{\o} Campus,
  4000 Roskilde, Denmark}

\begin{abstract}
The design process of current, state-of-the-art wind turbines relies on synthetic Gaussian wind field models formulated by the International Electrotechnical Commission IEC 61400-1. Atmospheric turbulence, however, exhibits extreme wind fluctuations or gusts that occur far more frequently than Gaussian statistics predict; a phenomenon known as intermittency. Whether this discrepancy matters for wind turbine loads remains an open question, as previous non-Gaussian models also alter second-order statistical quantities (e.g., kinetic energy spectra or coherences) that fully characterize Gaussian wind field models. Here, we adapt a superstatistical approach to extend any Gaussian wind-field model while preserving second-order statistical quantities. 
Using industry-standard aeroelastic simulations and tools, we assess how extreme wind-field fluctuations affect the structural load behavior of a 10 MW wind turbine under turbulent operating conditions. We find that strongly intermittent inflow systematically increases turbine loads: damage-equivalent loads increase by 1--2\%,  whereas short-lived extreme load events become on average 20--30\,\% more
frequent across wind speeds (up to 40\,\% for the tower-base fore-aft moment). The size distribution of these events is matched by an IEC model with a turbulence intensity about two percentage points higher, i.e.\ one turbulence category higher in the normal-operation design load cases. We attribute these increases to persistent intermittency in the load time series at time scales $\tau \lessapprox 3s$, set by the first minimum of the velocity correlation function in the rotating frame.
As $\tau$ increases with decreasing rotational frequency and therefore increasing rotor size, Gaussian design inflow may increasingly underestimate extreme loads in the next generation of large wind turbines.
\end{abstract}
\maketitle

Due to their ever-increasing rotor sizes, recent generations of wind turbines encounter a broad range of turbulent eddies, from gusts lasting a fraction of a second to slow variations over several minutes, and thus operate in inflow conditions that smaller turbines rarely encounter~\cite{wes-8-1071-2023}. These changing operating conditions, combined with the increasingly slender and elastic design of the rotor blades, affect fatigue and extreme loads experienced by turbines throughout their 20-30 year lifetime~\cite{wes-4-479-2019}, which directly translates to new types of component failures~\cite{hart2020review}, operation and maintenance costs~\cite{maples2013installation}, and ultimately, levelized cost of energy~\cite{stehly2024cost,wiser2021expert}. Consequently, more accurate characterizations and models of turbulent inflow to assess wind turbine loads have received renewed attention in recent years~\cite{liverud2025investigation,houck2026wind,rybchuk2026iea}.

Currently, the design process for every certified wind turbine involves aeroelastic simulations using synthetic turbulent inflow recommended by IEC 61400-1 standards~\cite{iec2019wind}, as direct numerical simulation or large-eddy simulations using the precise turbine geometry are too computationally expensive. In the normal turbulence model of the standard, the inflow is characterized by its turbulence intensity, which is prescribed through a reference value $I_\mathrm{ref}$
that defines the turbulence categories A+, A, B and C, from very turbulent to
moderately turbulent sites. Next to turbulence intensity, these synthetic inflow models reproduce key statistical quantities of atmospheric turbulence, such as the kinetic energy spectrum or coherence functions, by assuming a Gaussian-distributed wind field. Nonetheless, atmospheric turbulence exhibits extreme wind fluctuations, which occur more frequently at small scales and follow non-Gaussian or \textit{heavy-tailed}
distributions~\cite{wachter2012turbulent,Friedrich:2022aa}, a phenomenon known as
\textit{small-scale intermittency}~\cite{frisch:1995,Faust2015,friedrich2020non}. In other words, a Gaussian random wind field considerably underrepresents the extreme wind fluctuations that wind turbines experience in the field. For the larger and more flexible rotors of recent turbine generations, which sample these intermittent fluctuations across a broad range of scales, this discrepancy between real-world and simulated turbine inflow may become increasingly important for damage-equivalent and extreme loads.

Although numerous non-Gaussian wind-field models have been proposed, aeroelastic simulations with these models have yielded ambiguous results for turbine loads, without a clear trend~\cite{kleinhans2007continuous,kleinhans2009synthetic,Gontier_2007,yassin2021applying}. This is mainly due to two drawbacks of these models: First, adding non-Gaussian fluctuations also altered the energy spectrum or coherence of the wind field as prescribed by the IEC 61400-1, so that any change in loads could not be attributed to inflow intermittency alone. Second, non-Gaussian features were introduced only in time, whereas the wind field across the rotor remained Gaussian.  Berg et al.~\cite{berg2016gaussian} avoided this first drawback by comparing a non-Gaussian inflow from a large-eddy simulation (LES) with a Gaussian inflow with an identical spectrum and coherence, obtained by randomizing its Fourier phases. They showed that turbine dynamics act as an effective low-pass filter for non-Gaussian fluctuations and that second-order statistics dominate damage-equivalent and extreme loads. The use of LES, however, has the disadvantage that non-Gaussian features are not preserved at small scales due to eddy-viscosity-type subgrid models~\cite{lesieur2005large}. Moreover, concerning the second point, a rotating blade element samples spatial fluctuations across the rotor as rapid fluctuations in time~\cite{kristensen1982model}; models that are non-Gaussian only in time miss precisely these rotationally sampled extremes. In conclusion, it remains an open question whether small-scale non-Gaussian fluctuations in atmospheric inflow turbulence affect structural turbine loads.

To address this question, we adopt a \textit{superstatistical} random wind field algorithm~\cite{Friedrich:2022aa}, in which the Kaimal model of the IEC 61400-1 is modulated by fluctuating covariances, leading to the emergence of heavy-tailed small-scale statistics. This spatiotemporal superstatistical (ST-Super-) Kaimal wind field reproduces the spectrum and coherence of its Gaussian counterpart accurately, while carrying non-Gaussian statistics in both time and the rotor plane. We assess the effects of these extended IEC 61400-1 wind fields on wind turbine loads by performing aeroelastic simulations using the DTU 10\,MW reference turbine. Our key findings can be summarized as follows:
\begin{enumerate}
    \item Both wind fields share the same kinetic energy spectrum, coherence, and random
    phases, so \emph{any} difference in turbine response is caused by intermittency alone.
    \item Mean operating wind turbine quantities are unaffected, and damage-equivalent
    loads rise systematically by 1--2\,\%.
     \item Short-lived extreme load events occur 20--30\,\% more frequently on
    average, and up to 40\,\% more frequently, in the superstatistical model than in its
    Gaussian, IEC 61400-1-conforming counterpart.
    \item As the blades sample spatial non-Gaussian wind field structures over the rotor
    plane, intermittency persists in the load time series up to about half a rotational
    period ($\approx 2$--$3$\,s). This cut-off results from rotational sampling of the
    inflow combined with the rapid decay of the coherence model, which
    effectively suppresses non-Gaussian features at larger time scales.
    \item Matching the size distribution of the short-lived extreme load events within the Gaussian model
    requires raising the turbulence intensity by about two percentage points, i.e., by one
    turbulence category of the standard. In practice, a turbine certified for a given
    turbulence category may therefore experience extreme loads more often than its design
    assumes. Therefore, assessing the suitability of potential sites based on turbulence
    intensity alone may not be sufficient without also measuring intermittency on time
    scales from below a second to a few seconds.
\end{enumerate}
\begin{figure}[htbp]
    \centering
    \begin{subfigure}{.81\linewidth}
        \includegraphics[width=\linewidth]{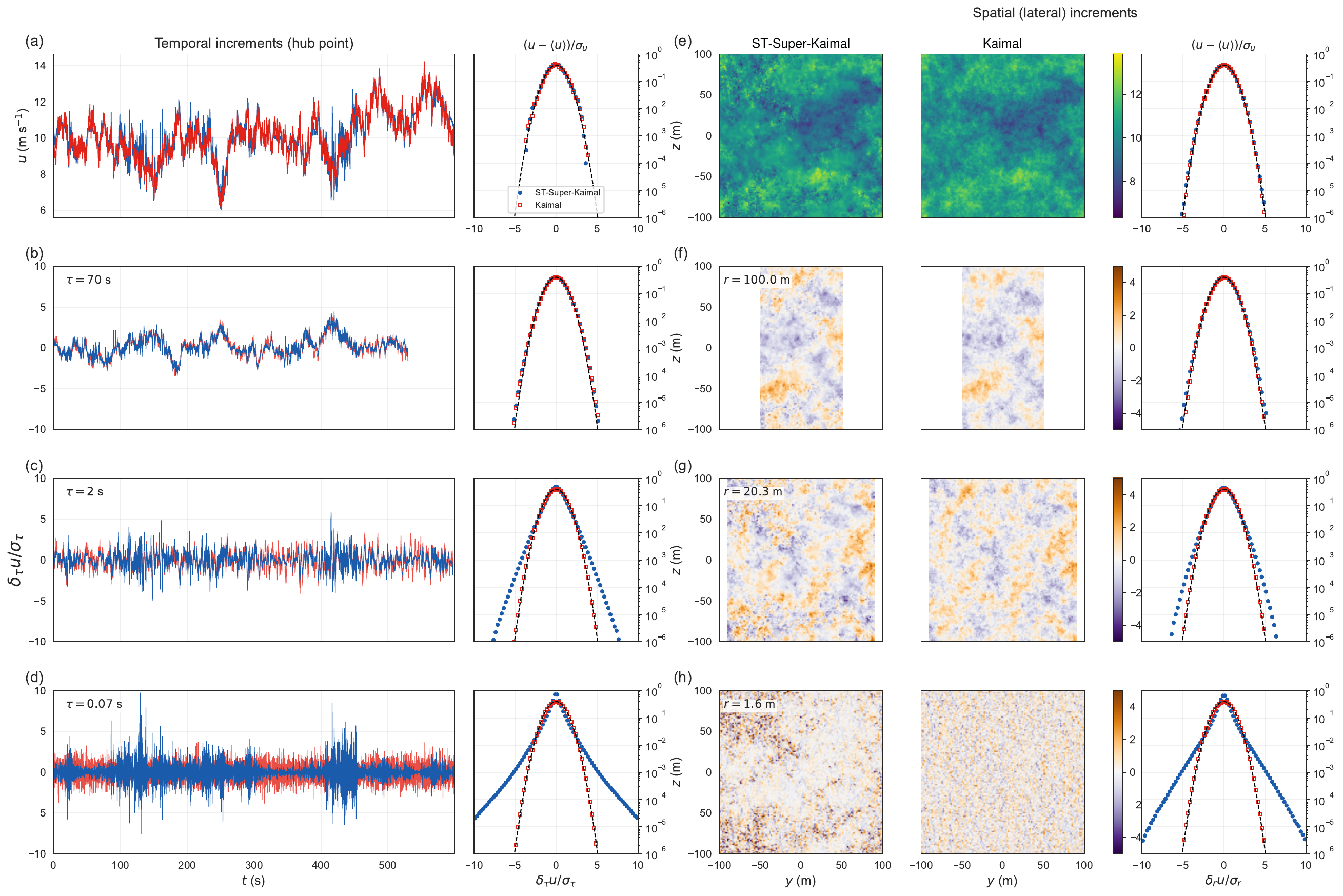}
    \end{subfigure}
     \caption{Schematic depiction of the phenomenon of small-scale intermittency: (a) Gaussian and non-Gaussian wind field $u(t, y, z)$ for a mean speed of 10 m/s. Both wind fields exhibit Gaussian one-point statistics. (b-d) show the velocity increment $\delta_{\tau} u= u(t+\tau, y,z)-u(t,y,z)$ of the time series in (a). At large time lags $\tau$ in (b), both signals exhibit similar fluctuations within a narrow band $|\delta_{\tau} u|< 5 \sigma_u$, whereas the intermittent fluctuation signal becomes spikier at smaller time scales (d). This is also reflected by the heavy-tailed distributions shown in (c-d). Small-scale intermittency is also present in the spatial increments, here represented by $\delta_{r} u= u(t,y+r,z)-u(t,y,z)$ and shown in panels (e-h).}    
\label{fig:schematic}
\end{figure}

\section*{Results}

\subsection*{Superstatistical extension of IEC 61400-1 wind fields}
\label{sec:methods}
The phenomenon of small-scale intermittency, which manifests itself by an increased probability of measuring extreme velocity fluctuations, is one of the central problems in the theory of turbulent flows and is observed in controlled wind tunnel and atmospheric turbulence measurements alike~\cite{frisch:1995,Faust2015,friedrich2020non}. 
This phenomenon is best illustrated by considering a wind field $u(t, y, z)$  (here, a synthetic wind field produced with the methodology outlined in the Methods section) in Fig.~\ref{fig:schematic}: The real-world intermittent or non-Gaussian wind field time series $u(t, y, z)$ for a fixed point $y$ and $z$ in the rotor plane is represented in Fig.~\ref{fig:schematic} (a) in blue and the Gaussian, IEC-type, signal in red. Both signals have the same one-point distribution, which is Gaussian. To assess small-scale velocity fluctuations on a time scale $\tau$, the simplest way is to consider velocity increments $\delta_{\tau} u= u(t+\tau, y, z)-u(t, y, z)$.  Fig.~\ref{fig:schematic} (b-d) shows this quantity for different scales $\tau$. At very large time lags (b), both signals lie within a band of five standard deviations $\sigma_{\tau} = \sqrt{\left \langle [\delta_{\tau} u]^2 \right \rangle}$. In fact, binning $\delta_{\tau} u$ at large scales in a histogram yields a Gaussian distribution for both Gaussian and non-Gaussian time series. For smaller time separations, however, the intermittent signal exhibits far more extreme fluctuations or bursts than its Gaussian counterpart, leading to heavy-tailed distributions shown in (c) and (d). Consequently, fluctuations of $|\delta_{\tau} u(t, y, z)|= 5 \sigma_\tau$ in the intermittent signal at $\tau =0.07$ s occur with a probability roughly 1000 times higher than in the Gaussian case. In the context of wind energy, the 10-min intermittent time series (blue) showed roughly 650 events where $\delta_{\tau} u \ge 5 \sigma_{\tau}$, and one would need to wait 44 days for the Gaussian model to produce the same number of events. Similarly, one can  
define spatial increments, e.g. $\delta_{r} u= u(t,y+r,z)-u(t,y,z)$, which are shown for a fixed time in Fig.~\ref{fig:schematic} (e-h). At the smallest separation ($r = 1.6$\,m, Fig.~\ref{fig:schematic}h), the increments of the Gaussian field form a homogeneous, fine-grained pattern across the rotor plane, whereas the intermittent field consists of extended calm regions interspersed with isolated, clustered patches of intense fluctuations. The small-scale variability of the intermittent field is thus concentrated in a small fraction of the rotor plane, which produces the heavy tails of the increment distribution.
       
The IEC 61400-1~\cite{iec2019wind} distinguishes between two turbulence models for turbine design: the Mann model of turbulent inflow~\cite{MANN1998269} and the Kaimal model with a coherence model due to Davenport~\cite{veers1984modeling,thedin2022investigations}. Both models are Gaussian wind-field models and are thus fully characterized by second-order statistics, e.g., the kinetic energy spectrum or spatial coherence across the rotor plane (see Methods). 

We extend the Kaimal model using superstatistics~\cite{BECK2003267,Friedrich:2022aa,Friedrich_2021}: the wind field is 
constructed using a mixture of Gaussian random fields whose correlation length fluctuates in space and time, weighted by a lognormal distribution. Superstatistics thus corresponds to a superposition of Gaussian statistics characterized by covariances with fluctuating length and time scales and admits heavy-tailed statistics of velocity increments at small scales, similar to the one shown in Fig.~\ref{fig:schematic}. For the Kaimal model, superstatistical Kaimal wind fields can be generated as temporal superstatistical (T-Super-Kaimal) wind fields by rescaling the time lags, spatial superstatistical (S-Super-Kaimal) wind fields by replacing the spatial separations, and spatiotemporal (ST-Super-Kaimal) wind fields by replacing both. In this study, we used ST-Super-Kaimal wind fields to assess how spatial and temporal non-Gaussian features affect turbine loads (see Methods for further characterization of T- and S-Super-Kaimal wind fields). 
\begin{figure}[htbp]
    \centering
    \begin{subfigure}{.48\linewidth}
        \includegraphics[width=\linewidth]{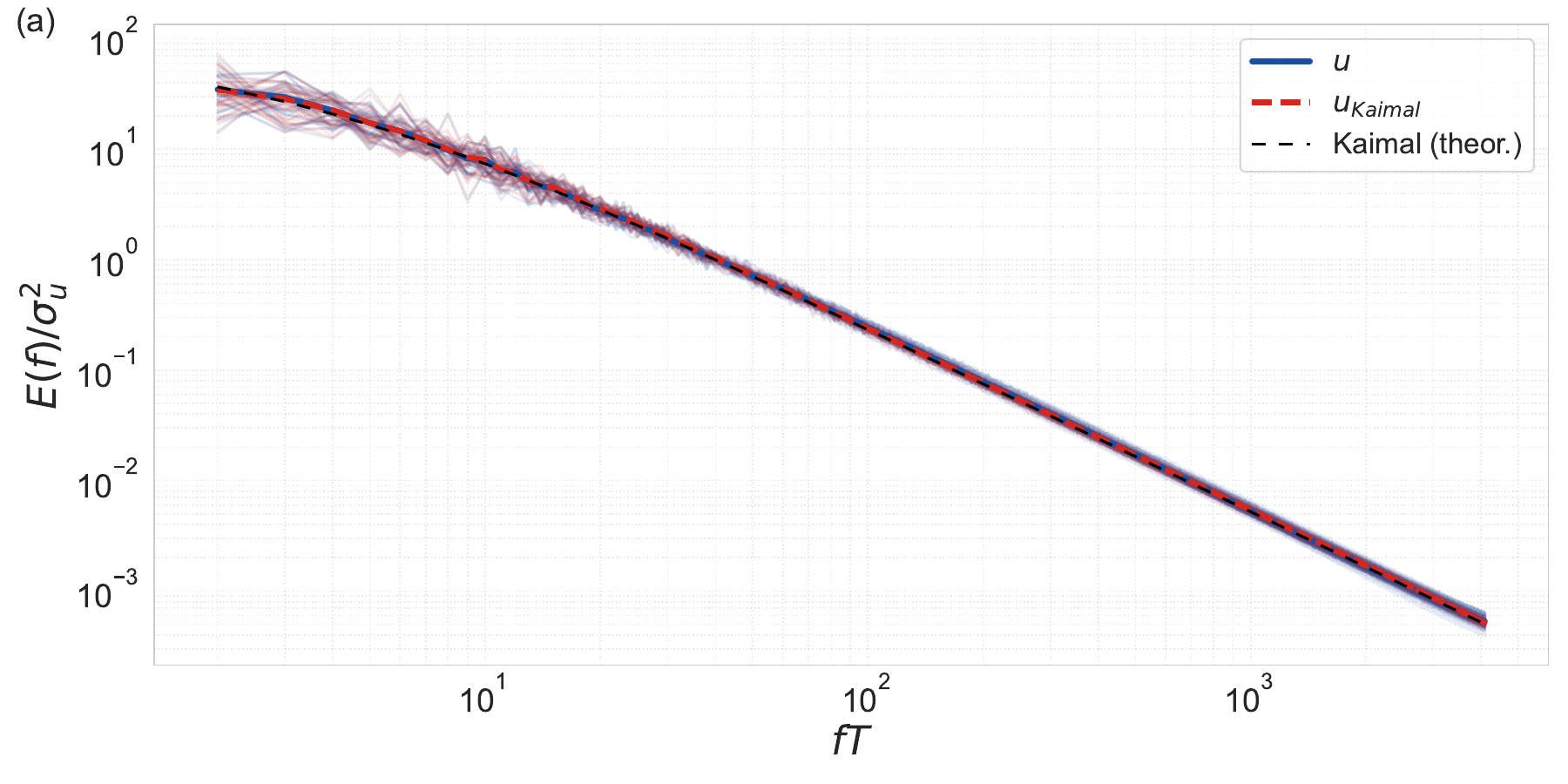}
    \end{subfigure}\hfill
    \begin{subfigure}{.48\linewidth}
        \includegraphics[width=\linewidth]{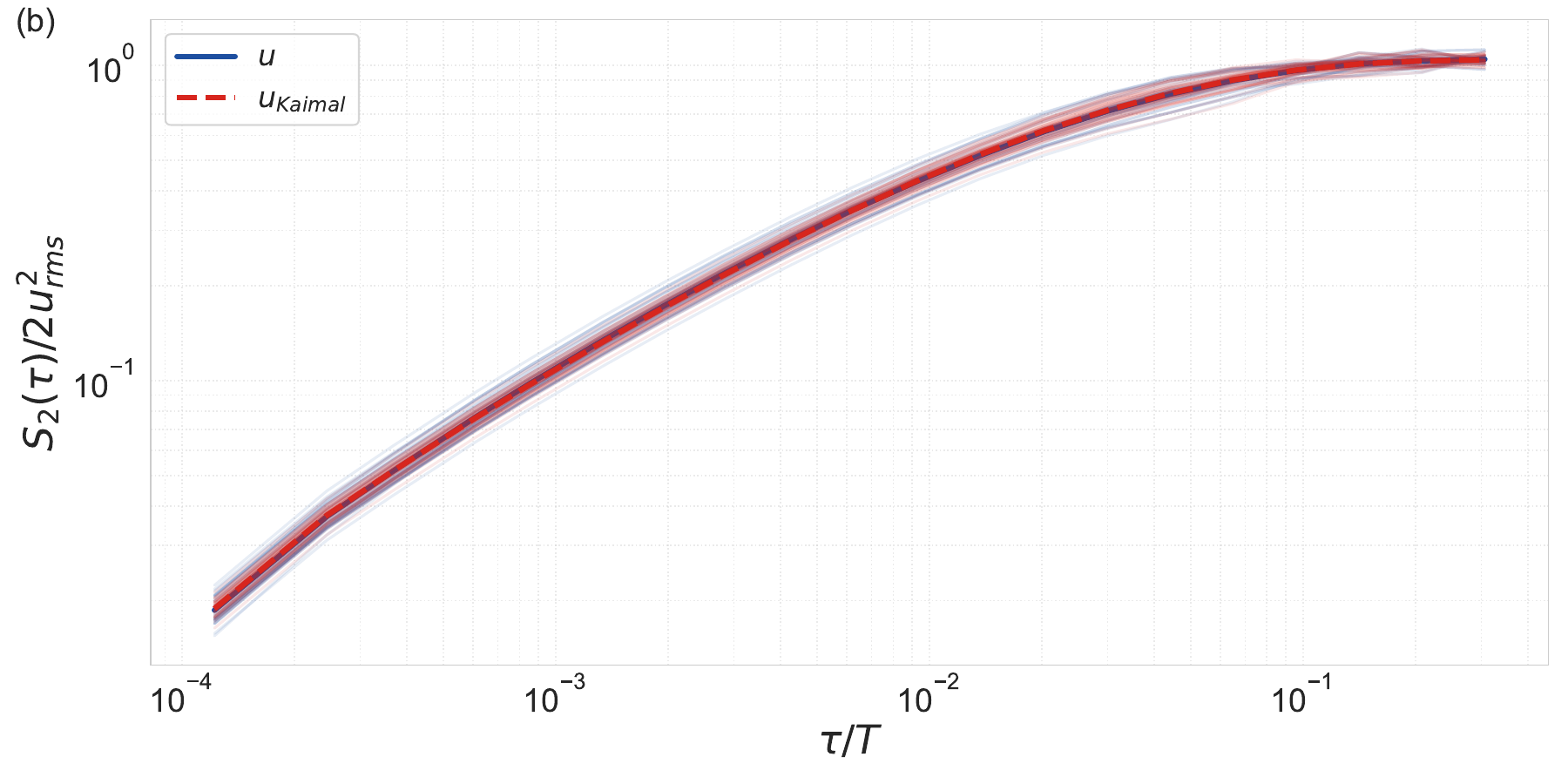}
    \end{subfigure}

    \vspace{0.5em}

    \begin{subfigure}{.48\linewidth}
        \includegraphics[width=\linewidth]{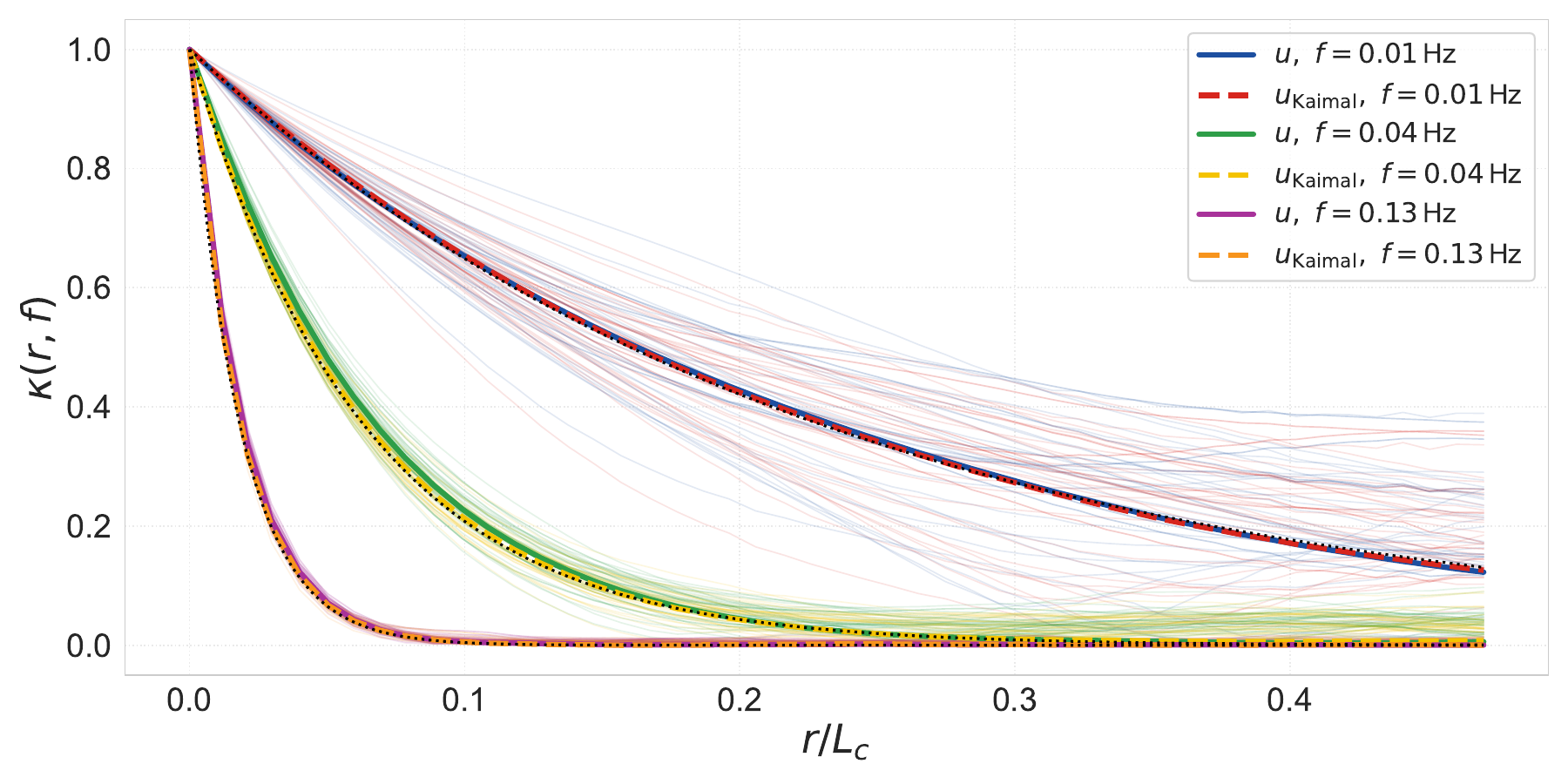}
        \end{subfigure}\hfill
         \begin{subfigure}{.46\linewidth}
          \includegraphics[width=\linewidth]{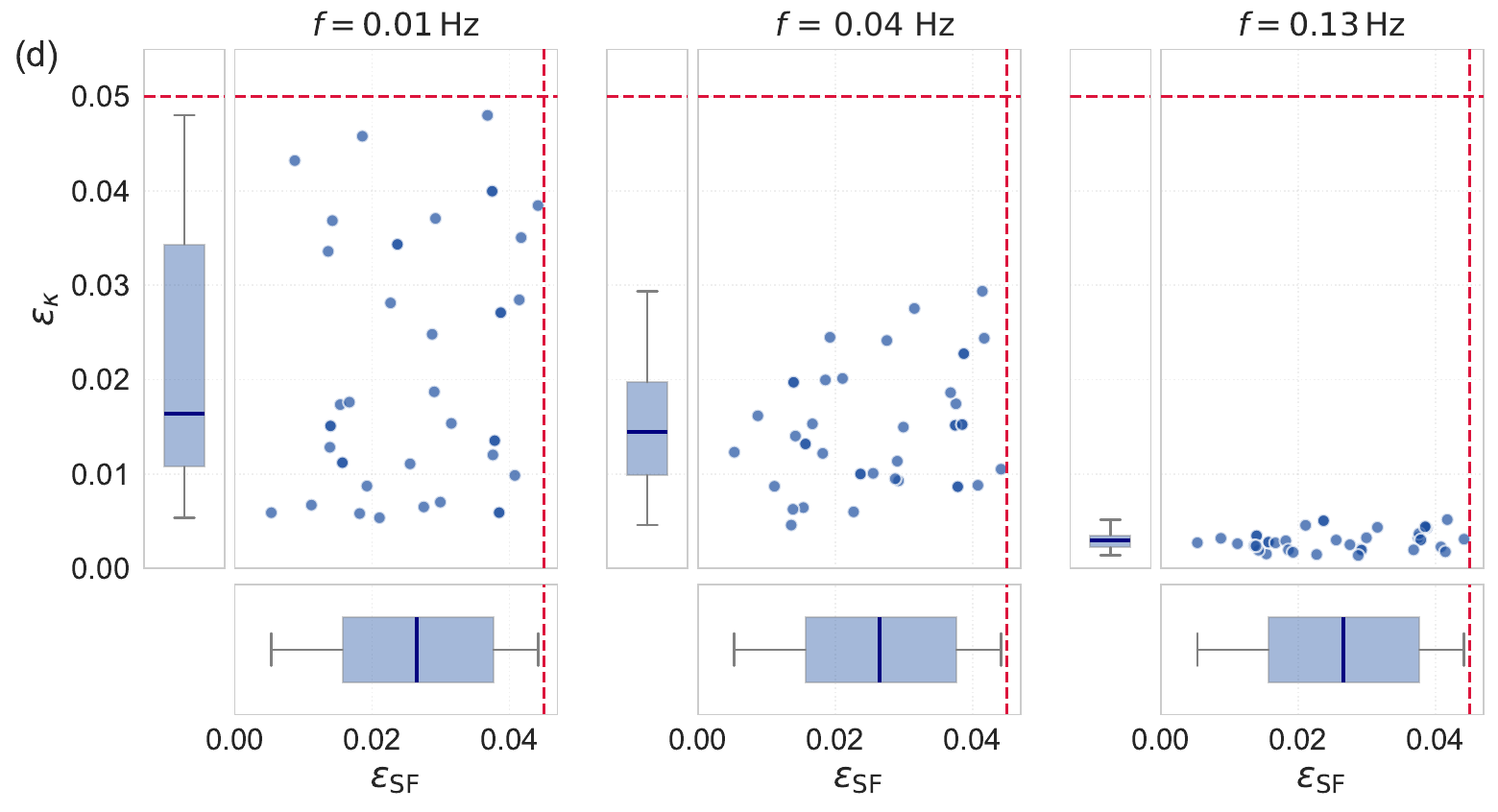}
       \end{subfigure}
    \caption{Second-order statistics of 40 ST-Super-Kaimal (blue) and Kaimal (orange) realizations with identical seeds ($V_{hub}=10$~m/s, TI 20\%, $61^2$ rotor-plane points over $D=200$~m, 8192 time steps over 600~s). Dashed: analytical Kaimal model. (a) Energy spectrum $E(f)$ of $u$-component. (b) Structure function $S_2(\tau)$ from Eq. (\ref{eq:struc}). (c) Coherence $\kappa(r,f)$ at three frequencies $f=0.01,0.04, 0.13$ Hz. (d) Error metrics $\varepsilon_\kappa$ and $\varepsilon_{SF}$ per realization, with rejection-sampling thresholds shown as red dashed lines.}
\label{fig:second_order}
\end{figure}

In contrast to earlier non-Gaussian models~\cite{kleinhans2007continuous,kleinhans2009synthetic,Gontier_2007,yassin2021applying}, the rescaling is chosen such that the averaged spectrum and coherence coincide
with those of the IEC Kaimal model, so that the two fields differ only in their
higher-order statistics (see Supplementary Note~1). Additionally, because the sampling algorithm is approximate, we impose quality control on second-order statistical quantities, e.g., the second-order temporal structure function and the coherence function, and reject ST-Super-Kaimal wind fields with absolute deviations in these statistics larger than a certain threshold compared to the original Kaimal wind fields with identical seeds (see Methods). 

\subsection*{Statistics of the superstatistical inflow}
\label{sec:fluid}
In this section, we present statistical quantities for the ordinary Kaimal wind field and the non-Gaussian ST-Super-Kaimal wind field. As a reference wind speed, we choose $V_{hub}=10$ m/s, which corresponds approximately to the rated wind speed of the DTU 10 MW model wind turbine (11.4 m/s) used for the aeroelastic simulations below. The wind fields were generated on a grid with $61^2$ points in the rotor plane spanning 200 m, and $8192$ points in time comprising $ 600$ s. Further parameters include a turbulence intensity of 20\% and an intermittency coefficient of $\mu =0.34$.  
Fig.~\ref{fig:second_order} (a) shows the kinetic energy spectrum $E(f)$ of the $u$-component for individual realizations (semitransparent curves). Although we also simulate $v-$ and $w-$ components, the $u$-component is the most relevant for wind turbine loads as it carries the most kinetic energy ($v-$ and $w-$ components have zero mean). The ensemble average of the 40 ST-Super-Kaimal wind field realizations (thick blue line) agrees well with the original Kaimal wind field (orange) and the theoretical prediction in Eq. (\ref{eq:kaimal_spec}). The larger scatter at low frequencies for both Kaimal and ST-Super-Kaimal reflects the natural sampling variability of the few large-scale structures in each 10-min record, which is retained by generating the fields on an extended domain rather than a periodic one the size of the rotor plane. The corresponding second-order structure function $S_2(\tau)$ is shown in Fig.~\ref{fig:second_order} (b). The ensemble averages of ST-Super-Kaimal and Kaimal wind fields agree fairly well, whereas the spread of individual ST-Super-Kaimal realizations (semitransparent blue curves) becomes notable at small time scales $\tau$. Nonetheless, due to the total error $\varepsilon_{SF}$ introduced by the rejection sampling (see Methods for further discussion of the rejection sampling algorithm), the error remains bounded. The same holds for the coherences $\kappa(r,f)$ shown in
Fig.~\ref{fig:second_order}(c) at three exemplary frequencies: $f = 0.01$\,Hz,
corresponding to quasi-static rotor loading, $f = 0.04$\,Hz, corresponding to
the slow response of rotor speed and pitch control, and $f = 0.13$\,Hz, which
lies close to the rotational frequency (1P) of the turbine. The greatest spread is clearly visible at low frequencies, but, similarly to the spread in $S_2(\tau)$ in Fig.~\ref{fig:second_order} (b), it remains bounded due to the rejection sampling at the frequency $f=0.01$ Hz. 
\begin{figure}[htbp]
    \centering
    \begin{subfigure}{.48\linewidth}
        \includegraphics[width=\linewidth]{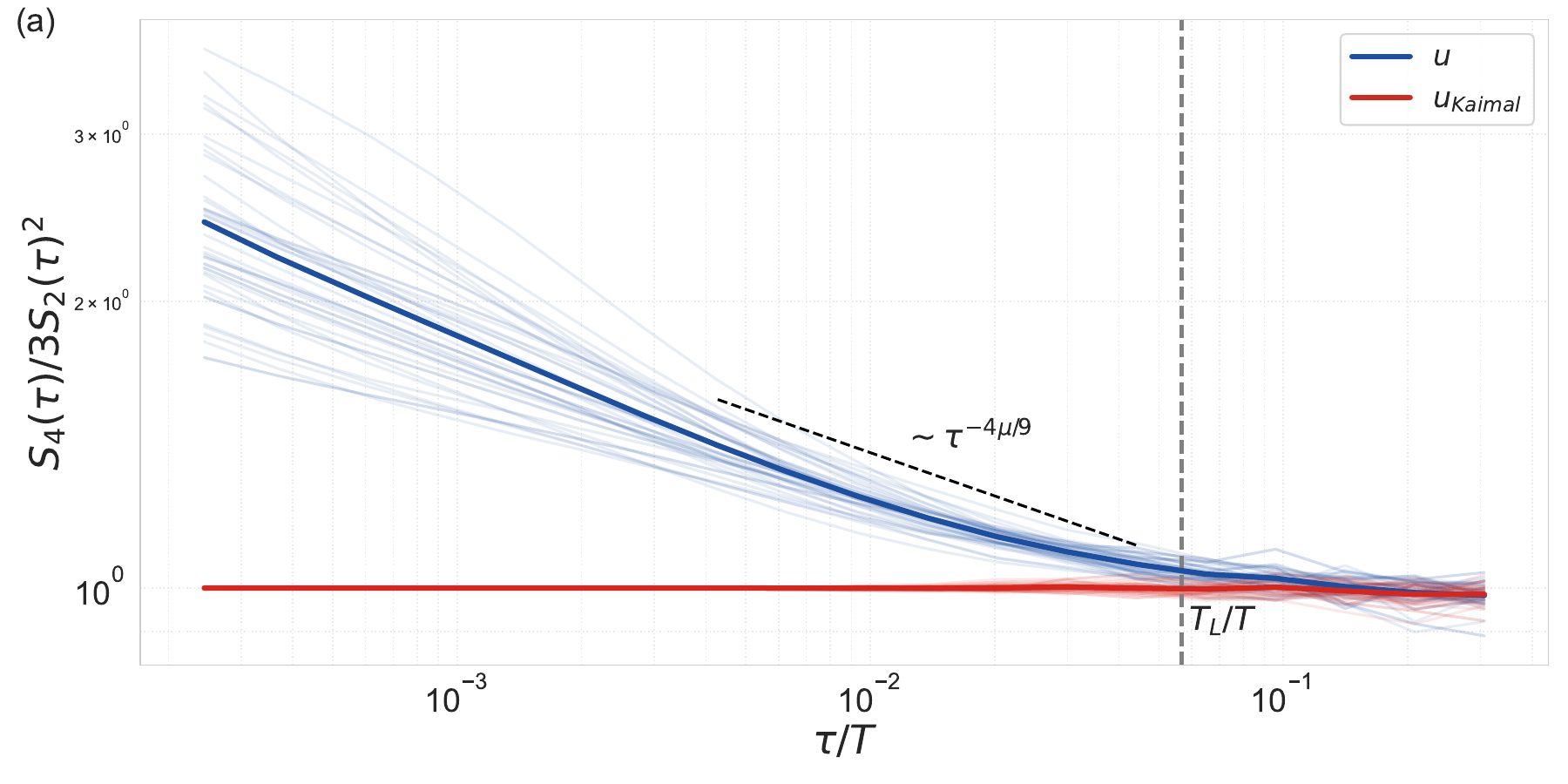}
    \end{subfigure}\hfill
    \begin{subfigure}{.48\linewidth}
        \includegraphics[width=\linewidth]{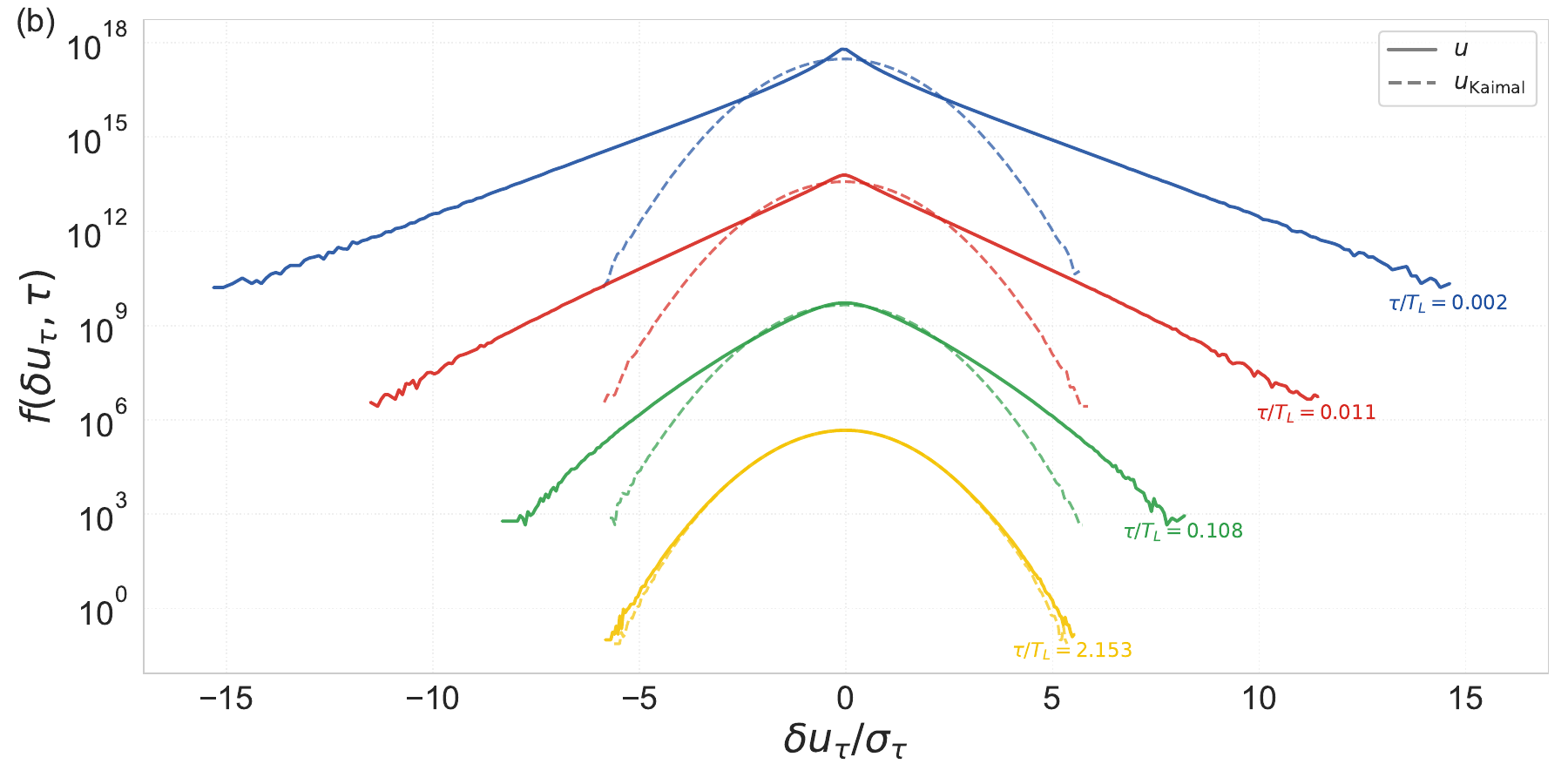}
    \end{subfigure}
    \caption{Higher-order statistical quantities of 
    ST-Super-Kaimal and original Kaimal wind fields. (a) Flatness of temporal velocity increments, (b) probability density function of temporal velocity increments $\delta u_{\tau}= u(t+\tau, y, z)-u(t, y, z)$.}  
    \label{fig:higher_order}
\end{figure}
To further assess the quality control and the implications of this rejection sampling, we show the error $\varepsilon_{\kappa}$ and $\varepsilon_{SF}$ between each ST-Super-Kaimal and Kaimal wind field realization in Fig.~\ref{fig:second_order} (d). Both error metrics appear uncorrelated; imposing an upper bound on one quantity does not reduce the error in the other. Furthermore, the error $\varepsilon_{\kappa}$ decreases considerably as frequency $f$ increases, implying that the $\varepsilon_{\kappa}=0.05$ error bound introduced at $f=0.01$ Hz is sufficient for quality control at higher frequencies.      

Turning to higher-order statistical quantities, Fig.~\ref{fig:higher_order} (a) depicts the so-called flatness $S_4(\tau)/3 S_2(\tau)^2$ of temporal velocity increments $\delta u_{\tau}= u(t+\tau, y, z)-u(t, y, z)$ (see Eq. (\ref{eq:struc}) in Methods for further definition). As expected, the original Kaimal wind field has temporal velocity increments that are Gaussian distributed at all scales $\tau$, corresponding to a flatness of exactly 1, with deviations in individual realizations (semitransparent red curves) visible only at scales larger than the correlation time $T_L= L_u/V_{hub}$. The ST-Super-Kaimal wind fields show increasing flatness as the scale $\tau$ decreases. The correlation time $T_L$ marks the emergence of intermittent fluctuations; above it, the flatness tends to 1, i.e., large-scale temporal velocity increments are Gaussian distributed. The flatness of individual ST-Super-Kaimal realizations (semitransparent blue curves) deviates considerably from the ensemble average (blue curve). The theoretical prediction of $S_4(\tau)/3 S_2(\tau)^2 \sim \tau^{-4\mu/9}$ (dashed line) is only fulfilled at around $\tau \lesssim T_L$ and the ensemble-averaged flatness increases more sharply at smaller $\tau$. This effect seems to stem from additional non-Gaussian fluctuations in the rotor plane (for the flatness calculation, we also average over $y-z$ coordinates). As shown below, this sampling of spatial fluctuations also becomes important for blade loads affected by rotational sampling of the rotor plane by the blade.  Fig.~\ref{fig:higher_order} (b) conveys the same message as (a) and depicts the probability density functions (PDFs) of temporal velocity increments $\delta u_{\tau}$ at different $\tau$. For $\tau \gg T_L$, both ST-Super-Kaimal and Kaimal wind fields have Gaussian velocity-increment distributions (parabolas in semi-logarithmic representation). At time scales $\tau \ll T_L$, the ST-Super-Kaimal PDFs exhibit heavy-tail behavior with extreme wind field fluctuations of, e.g., 10 times the standard deviation $\sigma_\tau = \sqrt{\langle \delta u_{\tau}^2\rangle}$ being observed far more frequently than their Gaussian-Kaimal counterparts (dashed lines).

\subsection*{Mean operating quantities and loads}
\label{sec:aeroelastic}
We simulated the response of the DTU 10\,MW reference turbine~\cite{bak2013description} with the aeroelastic code HAWC2 to 100 identically seeded pairs of ST-Super-Kaimal and Kaimal wind fields for each mean wind speed between 6 and 16 m/s (see Methods for details of the simulation setup).
Supplementary Figs.~1 and~2 depict the mean values of the main turbine operational quantities and turbine load channels, respectively.
Across the analyzed wind speed range,  the mean values of all six load channels and all six turbine operational quantities are indistinguishable between ST-Super-Kaimal and Kaimal inflow. The only visible scatter is in the yaw-bearing pitch and yaw moments, and the two bands fully overlap there. The non-Gaussian inflow therefore leaves the turbine's mean operating point and mean loading unchanged, which we attribute to the quality control imposed on second-order statistical quantities, as shown in Fig.~\ref{fig:second_order}.

\subsection*{Damage-equivalent loads}
\begin{figure}[htbp]
    \centering
    \begin{subfigure}{.96\linewidth}
        \includegraphics[width=\linewidth]{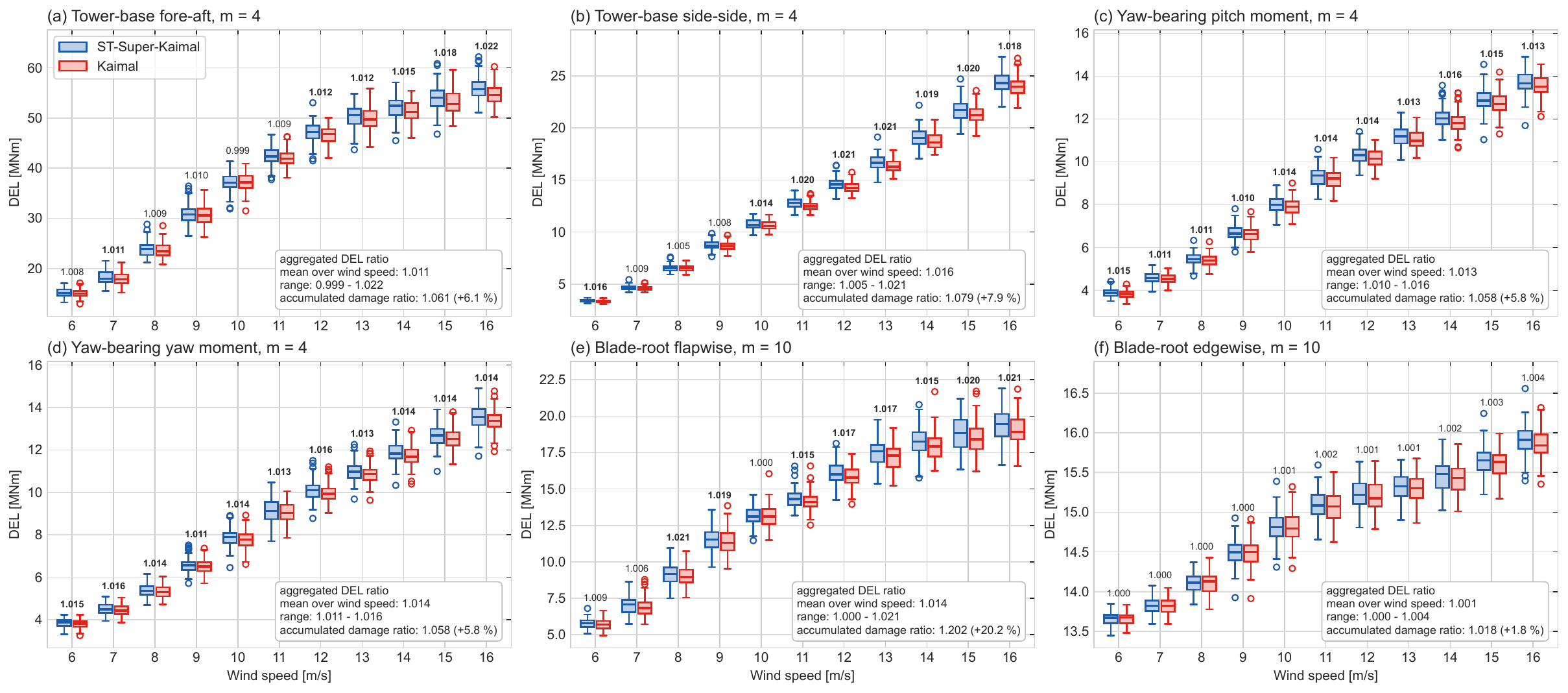}
    \end{subfigure}\hfill
    \caption{Damage equivalent loads for the same load channels as Supplementary Fig.~2. Ratios were calculated using Eq. (\ref{eq:del_agg}) and are depicted on top of the boxes.}
    \label{fig:del}
\end{figure}

To determine damage-equivalent loads (DEL), we extracted $n_i$ load cycles with amplitudes $\Delta L_i$ from the corresponding moment time series using rainflow counting. Hence, for each realization, we calculated 
\begin{equation}
	\textrm{DEL} = \left( \frac{\sum_i n_i (\Delta L_i)^m}{N_{ref}}\right)^{1/m}\;,
\end{equation}
where we choose $N_{ref}=550$, corresponding to 1 Hz constant-amplitude cycles in the equivalent load (the total length of the time series after removing the transient was 550 s).
Fig.~\ref{fig:del} shows box plots of the DEL for the same load channels as Supplementary Fig.~2 across the analyzed wind speed range, respecting material properties through the W\"ohler coefficient ($m=4$ for steel structures and $m=10$ for composite materials).
Notably, DEL of the ST-Super-Kaimal model increases across all load channels and wind speeds.

\begin{figure}[htbp]
    \centering
    \begin{subfigure}{.96\linewidth}
        \includegraphics[width=\linewidth]{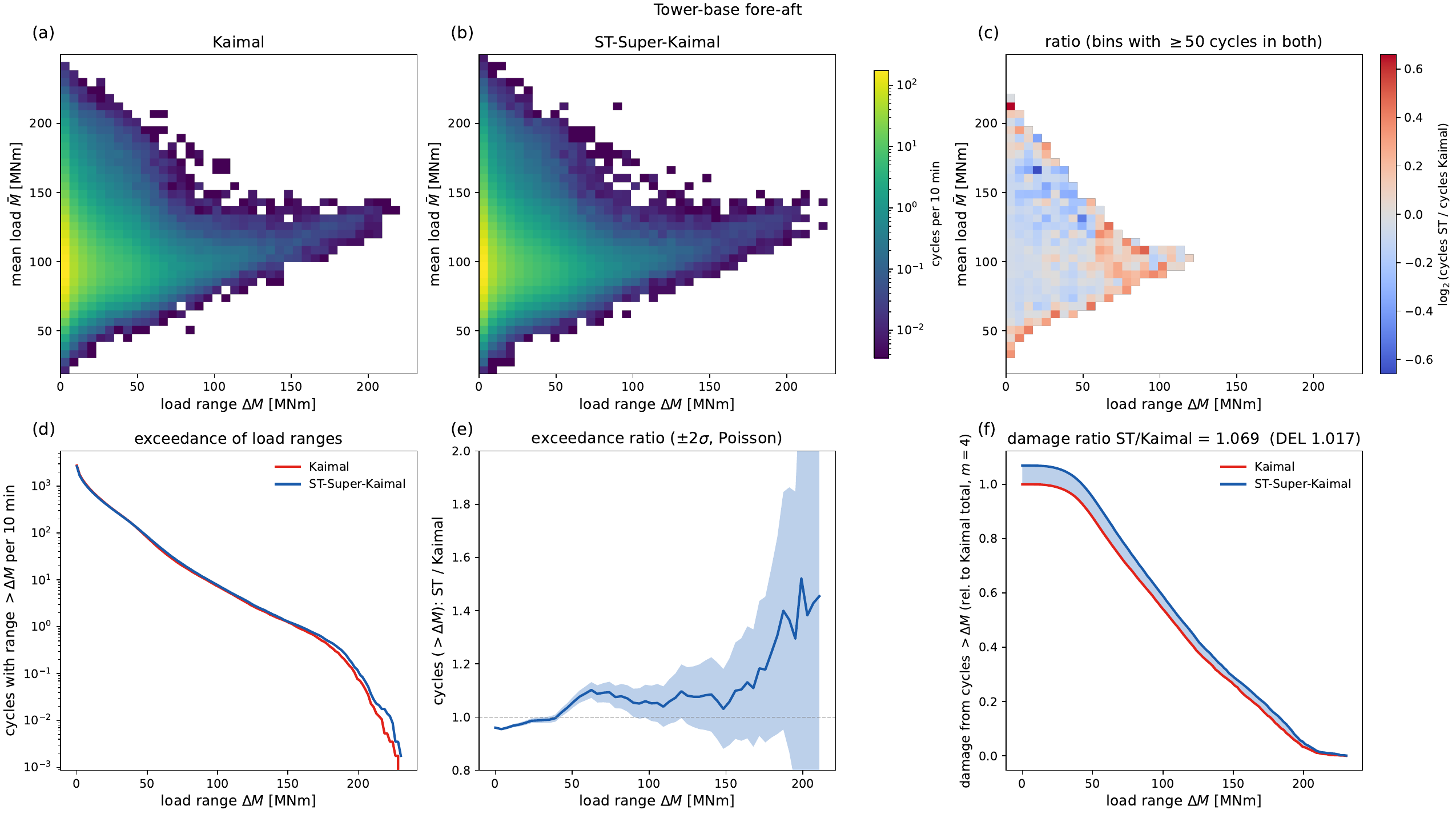}
    \end{subfigure}\hfill
    \caption{Rainflow analysis of the tower-base fore-aft moment at $V_{hub} = 15\,\mathrm{m\,s^{-1}}$ (300 realizations each). (a, b) Rainflow matrices, cycles per 10\,min. (c) Ratio of the matrices (bins with $\geq 50$ cycles in both). (d) Number of cycles exceeding a load range $\Delta M$. (e) Ratio of the exceedance curves with $\pm 2\sigma$ Poisson uncertainty. (f) Fatigue damage ($m = 4$) from cycles exceeding $\Delta M$, relative to the total Kaimal damage. Intermittent inflow shifts cycles from small ($\Delta M < 35\,\mathrm{MNm}$) to intermediate and large ranges, increasing the damage by 6.9\,\%.}
    \label{fig:rainflow_tower}
\end{figure}

For better comparison, we aggregate the total accumulated damage over multiple wind field realizations $N$ 
\begin{equation}
\textrm{DEL}_{agg}=\left( \frac{\sum_{\tilde n}^{N}\sum_{i} n_{i,\tilde n} (\Delta L_{i,\tilde n})^m}{N_{ref}N}\right)^{1/m}\;,
    \label{eq:del_agg}
\end{equation}
and calculate  $\textrm{DEL}_{agg}$ ratios between ST-Super-Kaimal and Kaimal model, as indicated above the boxes in Fig.~\ref{fig:del}. For the yaw-bearing pitch and yaw moments, which respond to asymmetric loading across the rotor disc, the DEL increase is 1.3-1.4 \% on average, nearly independent of wind speed. For the tower-base fore-aft and blade-root flapwise moments, the effect grows with wind speed, reaching 2.2 \% and 2.1 \% at 16 m/s, respectively. The accumulated damage scales with the $m$-th power of DEL and thus increases by 5.7-7.9 \% for the steel components ($m =4$) and 1.8-20.2 \% for the composite blades ($m =10$). Here, the gravity-dominated blade-root edgewise moment is essentially unaffected (+0.4 \% in DEL at 16 m/s). In summary, under intermittent inflow with second-order statistics matched to the IEC 61400-1 Kaimal model, the DELs increase systematically for all turbulence-driven load channels. The increase of 1--2\,\% is small compared with the seed-to-seed variability of individual realizations, but it is resolved by
the paired comparison of identically seeded wind fields, and the W\"ohler
exponent amplifies it to approximately 7 \,\% in accumulated damage for the steel
components and up to 20\,\% for the composite blade root. This small sensitivity is
consistent with Liverud Krathe et al.~\cite{liverud2025investigation}, who found
that fatigue estimates are governed by second-order statistics, with
main-bearing fatigue differing between Gaussian wind-field models due to
their different spatial and temporal correlations.
For a more detailed analysis of the distribution of load-cycle counts across load channels, we show the rainflow matrix of the tower-base fore-aft moment at $V_{hub}=15$ m/s in Fig.~\ref{fig:rainflow_tower}, obtained from 300 realizations. As expected from the above analysis, the bulk of the load cycles remains largely unaffected, and intermittency does not scale the load cycles uniformly but redistributes them: small cycles ($\Delta M < 35\,\mathrm{MNm}$) become 2--4\,\% less frequent, while cycles with $\Delta M \approx 45$--$80\,\mathrm{MNm}$ become 5--9\,\% more frequent (Fig.~\ref{fig:rainflow_tower}(e)). These intermediate-to-large cycles account for most of the additional fatigue damage. For the blade-root flapwise moment, the picture differs as shown in Supplementary Fig.~3: the exceedance curves of both inflow types coincide up to $\Delta M \approx 25\,\mathrm{MNm}$, and the excess under intermittent inflow is confined to the largest cycles, which become 20--60\,\% more frequent above about 30\,MNm (Supplementary Fig.~3). Because the high W\"ohler exponent of the composite blade ($m = 10$) weights these rare cycles heavily, they alone raise the fatigue damage by about 24\,\% at 15 m/s, four times the increase found for the tower.

 To further assess the signature of the intermittent inflow in the aeroelastic response, we therefore analyze extreme loads and the persistence of intermittency in the load time series in the following section.

\subsection*{Persistence of intermittency and local load extremes}
\label{sec:persistence}
To assess how the small-scale intermittency in the inflow is reflected in the load time series, we computed the flatness of their continuous wavelet coefficients. Increments are only weakly localized in frequency, so the strong deterministic 1P and 3P loading leaks into them at most time scales; the Morlet wavelet, in contrast, acts as a narrow band-pass filter that isolates the fluctuations around a given time scale. Each load signal $M(t)$, of duration
$550\,\mathrm{s}$ after discarding the initial $50\,$ s and sampled at
$d t = 0.01\,\mathrm{s}$, was transformed using a complex Morlet wavelet (bandwidth
parameter $1.5$, center frequency $1$), for
which the wavelet scale $s$ corresponds directly to the Fourier period $\tau = s\,\Delta t$. For each scale, the flatness
was computed from the real part $W_r(\tau,t)$ of the wavelet coefficients as
\begin{equation}
  F(\tau) = \frac{\left\langle W_r(\tau,t)^4 \right\rangle}
                 {3\left\langle W_r(\tau,t)^2 \right\rangle^{2}}.
  \label{eq:flatness}
\end{equation}
\begin{figure}[htbp]
    \centering
    \begin{subfigure}{.48\linewidth}
        \includegraphics[width=\linewidth]{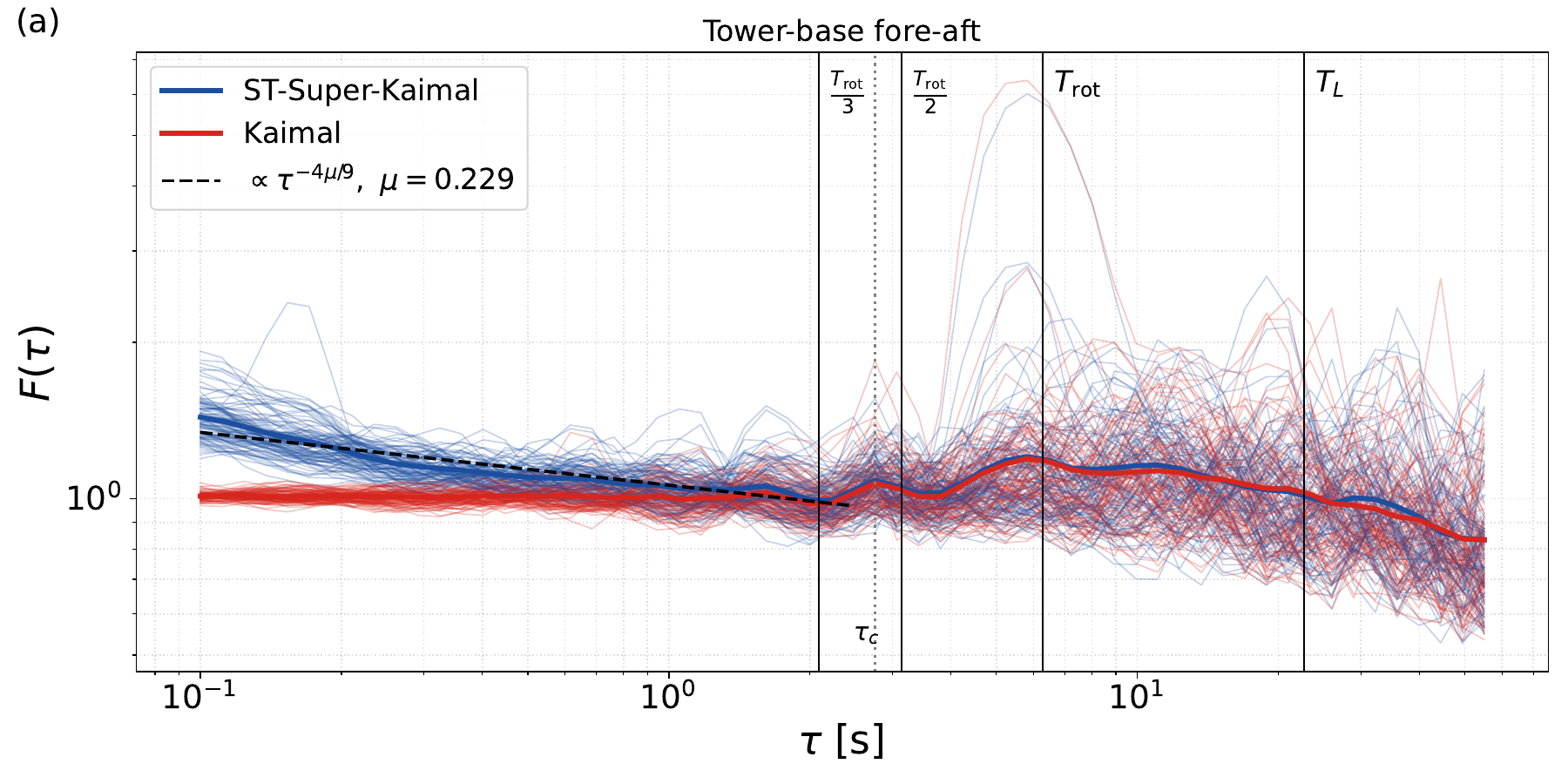}
    \end{subfigure}\hfill
    \begin{subfigure}{.48\linewidth}
        \includegraphics[width=\linewidth]{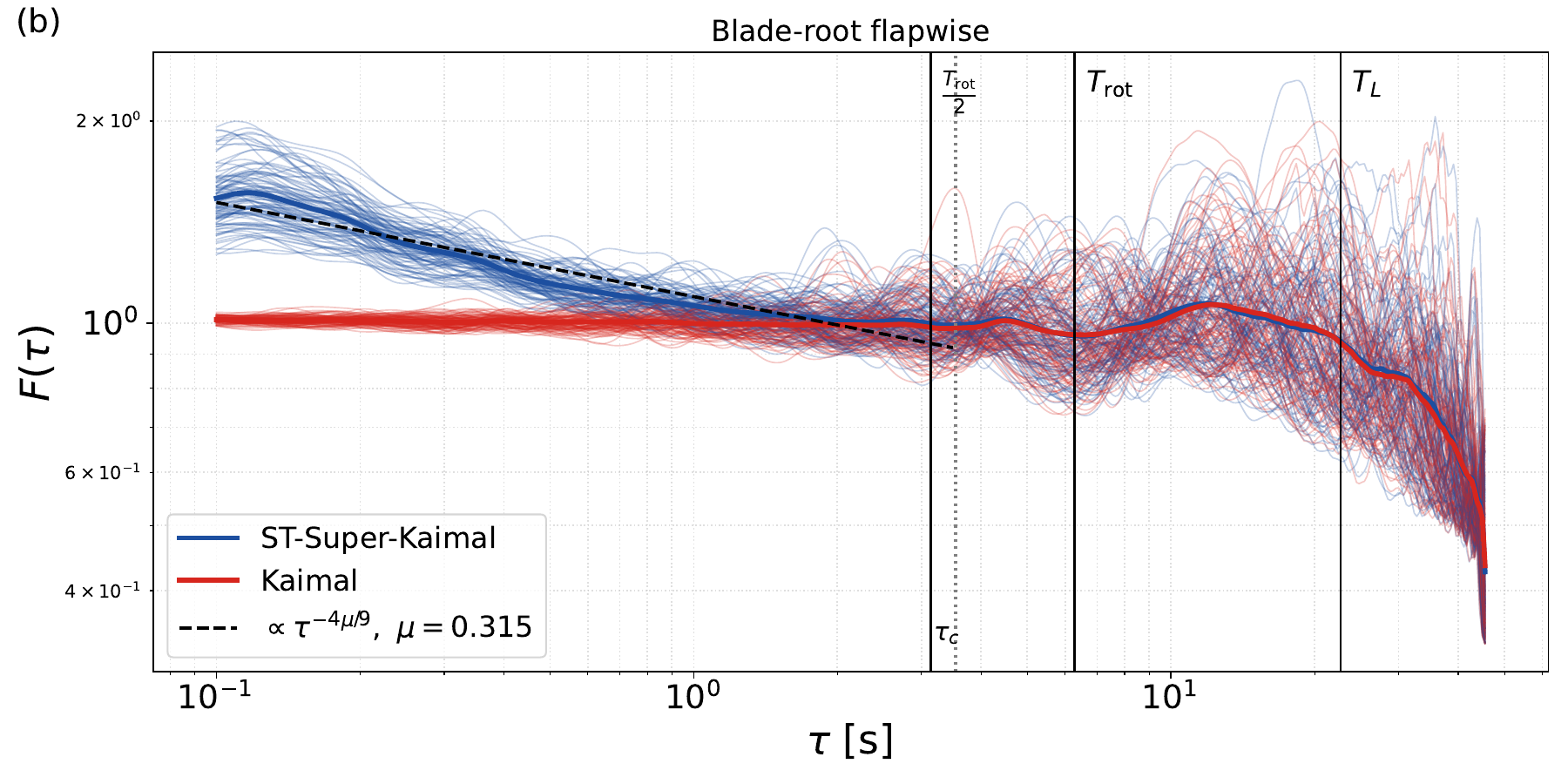}
    \end{subfigure}\\
    \centering
      \begin{subfigure}{.48\linewidth}
        \includegraphics[width=\linewidth]{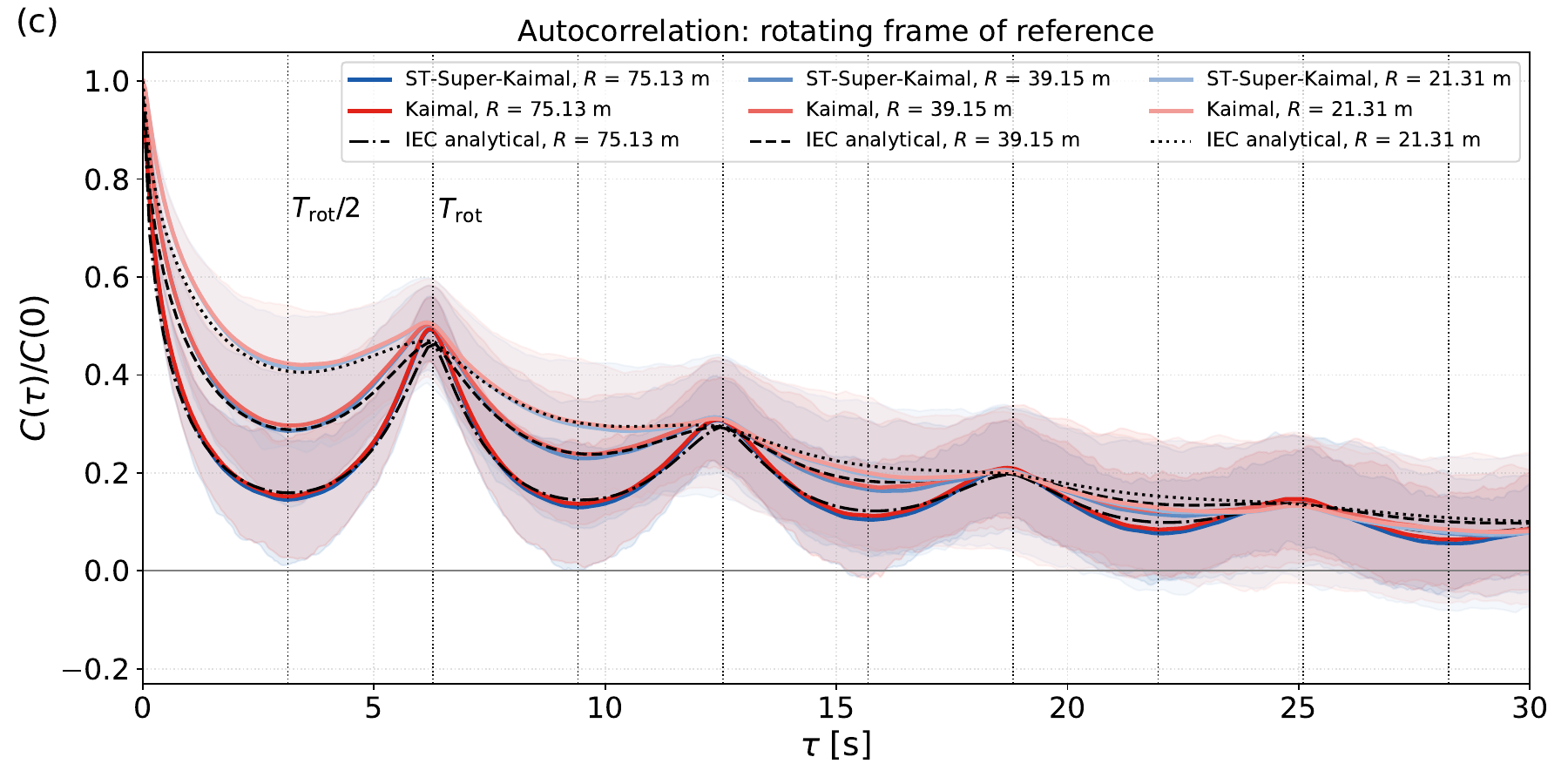}
    \end{subfigure}\hfill
      \begin{subfigure}{.48\linewidth}
        \includegraphics[width=\linewidth]{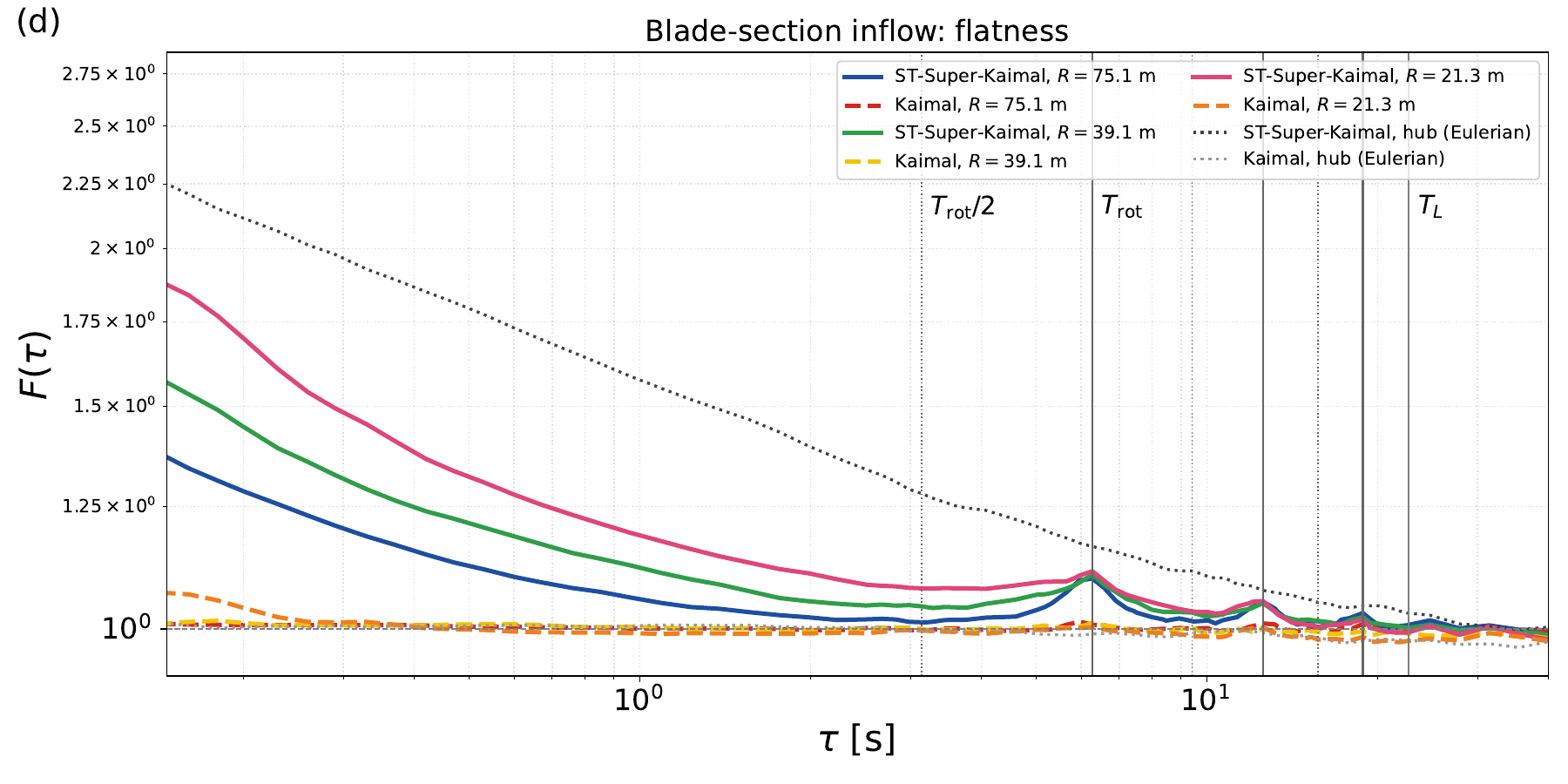}
    \end{subfigure}
    \caption{(a) Flatness of wavelet coefficients of tower-base fore-aft and (b) blade-root flapwise moments for the ST-Super-Kaimal (blue) and ordinary Kaimal model (orange). The time scale $\tau_c$ indicates deviations between $F(\tau)$ of Kaimal and ST-Super-Kaimal by more than 1\% and was used to fit $F(\tau)$ for $\tau \le \tau_c$. (c) Autocorrelation of the wind speed $u({\bf x}(t)) $ in the blade's rotating frame, ${\bf x}(t)= [V_{hub}t, R \cos \Omega t, R \sin \Omega t]$. The first minimum at $\tau^{\star}\approx T_{\textrm{rot}}/2= \pi/ \Omega$ agrees fairly well with the onset of intermittency in the blade-root flapwise moments at $\tau_c$ in (a-b). (d) Flatness of wind speed increments $u({\bf x}(t+\tau))-u({\bf x}(t))$ in the blade's rotating frame for different $R$. The dashed curve indicates the flatness in the fixed (Eulerian) frame of reference centered in the rotor hub. Unlike in (a) and (b), the time scale $\tau$ is shown here only for $\tau>2 \textrm{d}t_{box}$ as the flatness saturates for smaller $\tau$ due to the temporal interpolation performed in HAWC2.}
    \label{fig:flatness_wavelet}
\end{figure}
Fig.~\ref{fig:flatness_wavelet} shows the flatness for (a) tower-base fore-aft and (b) blade-root flapwise moments for the ST-Super-Kaimal (blue) and ordinary Kaimal model (red) at $V_{hub}=15$ m/s. At large time scales, non-Gaussian and Gaussian load signals show similar average flatness, whereas the signature of the non-Gaussian inflow is visible only at time scales smaller than $\tau_c \approx 2.75$ s for tower-base fore-aft in (a) and $\tau_c \approx 3.54$ s for the blade-root flapwise moment in (b). We determined this timescale by imposing a tolerance where $F(\tau)$ between Gaussian and non-Gaussian curves deviates by more than 1\%. This time scale roughly corresponds to the turbine's 2P excitation. We can explain this decorrelation by the fast exponential decay of the Kaimal coherences. To this end, we consider a wind speed time series $u({\bf x}(t))$ in the rotating frame of the blade ${\bf x}(t)= [V_{hub}t, R \cos \Omega t, R \sin \Omega t]$. The correlation function $C(\tau)=\langle u({\bf x}(t+\tau))u({\bf x}(t))\rangle$ is calculated in Supplementary Note~2 and has its first minimum at $\tau^{\star} \approx\frac{\pi}{\Omega}$ (2P). Fig.~\ref{fig:flatness_wavelet}(c) shows that the autocorrelation function $C(\tau)/C(0)$ at $R=75.1, 39.1, 21.3$ m recorded by HAWC2 in the rotating frame agrees fairly well with the analytical predictions derived in Supplementary Note~2, with deviations emerging at multiples of $T_{\textrm{rot}} = 2\pi/\Omega$ most likely due to spatial and temporal interpolation performed in HAWC2. Moreover,  the minimum of the autocorrelation sits at $C(\tau^{\star})/C(0)\approx e^{-0.12 ab R/L_c}$, and is, due to the particular coherence parameters in the IEC 61400-1 $a$ and $b$, rather small at the blade tip. This also affects the flatness $F(\tau)$ calculated from the increments of $u({\bf x}(t))$, i.e., the intermittency measured in the rotating blade system at different distances $R$ from the rotor hub in Fig.~\ref{fig:flatness_wavelet}(d): It is mainly confined to time scales $\tau<T_{\textrm{rot}}$, but increases for decreasing distances $R$ from the rotor hub, with the plateau at $\tau=T_{\textrm{rot}}/2$ shifting upwards. For reference, the fixed (Eulerian)-frame flatness recorded in the rotor hub (dashed line) extends to significantly larger $\tau$ up to $T_L= L_u/V_{hub}$, where $L_u$ is the correlation length (see Methods for further details and also compare to Fig.~\ref{fig:higher_order}(b)). In other words, the rotational sampling by the turbine blades, combined with the strong decay of spatiotemporal correlations mainly dictated by the coherence parameters of the Kaimal model, filters the intermittency in the inflow and confines it largely to time scales $\tau <T_{\textrm{rot}}$. 

 Nonetheless, the intermittent inflow leaves a clear signature in the load moment time series at scales below roughly 2-3 s, which is then directly related to the plateau at round $T_{\textrm{rot}}/2$ in Fig.~\ref{fig:flatness_wavelet}(d) corresponding to the minimum of $C(\tau)$ in Fig.~\ref{fig:flatness_wavelet}(c), which is more pronounced at larger $R$. 
These short, and intense excursions do not change the bulk of the load cycles, but they enlarge a small fraction of them: as the rainflow analysis in Fig.~\ref{fig:rainflow_tower}(e) showed, cycles shift from small to
intermediate and large ranges. This explains why the DEL increase remains limited to 1-2 \% despite the pronounced small-scale intermittency of the loads. This motivates looking at extreme loads, where short, intense events may matter more than in the cycle-weighted DEL. 
\begin{figure}[htbp]
    \centering
    \begin{subfigure}{.98\linewidth}
        \includegraphics[width=\linewidth]{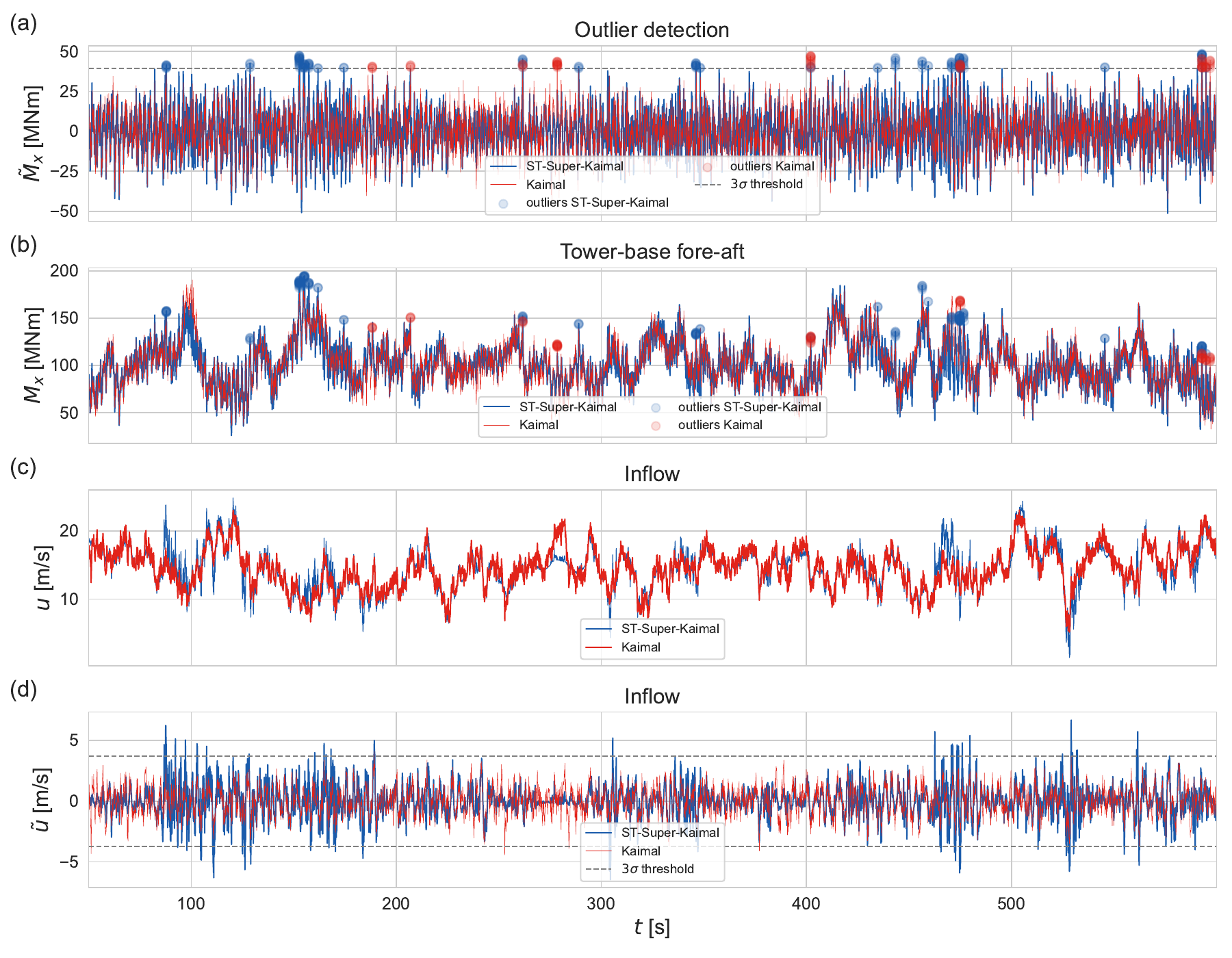}
    \end{subfigure}\hfill
     \caption{Estimation of extreme loads by the outlier detection method described in the text. (a) Poor wavelet transform $\tilde{M}_x(t,\tau_c)$ of the tower-base fore-aft load time series with $3\sigma_\mathrm{K}$ threshold.  (b) ST-Super-Kaimal load time series $M_x(t)$ (256 outliers) has 149 more outliers than the Kaimal load time series (107 outliers) shown in (b). (c) Inflow wind speed $u(t)$ at hub height corresponding to the load time series in (b). (d) $\tilde{u}(t,\tau_c)$ of the inflow time series in (c).}
    \label{fig:extreme_loads_method}
\end{figure}
To identify such short-lived, intense load events, we use the ``poor'' wavelet instead of
the Morlet wavelet used to calculate the flatness of the load time series. The poor wavelet
is compact in time and non-oscillatory, so that each burst yields a single, well-localized
peak~\cite{lengyel2024python}. To this end, we first isolate the fast load fluctuations by
subtracting from each moment signal $M(t)$ its local mean over a window of total width
$\tau_c$ centered on each time instant, excluding the instant itself, $\tilde{M}(t, \tau_c) = M(t) - \langle M(t') \rangle_{|t'-t| \le \tau_c/2,\; t' \neq t}$,
where $\tau_c$ is the time scale below which the flatness analysis revealed non-Gaussian
load statistics (Fig.~\ref{fig:flatness_wavelet}(a-b). A load event is then defined as a
continuous excursion of $\tilde{M}(t, \tau_c)$ above the threshold
$\langle \tilde{M} \rangle_\mathrm{K} + 3\sigma_\mathrm{K}$, where
$\langle \tilde{M} \rangle_\mathrm{K}$ and $\sigma_\mathrm{K}$ denote the mean and standard
deviation of the filtered signal of the Kaimal realizations (the standard deviation of the load time series of the ST-Super-Kaimal wind field is nearly identical). Each such excursion counts as one
event, and its excess $\Delta M_\mathrm{e}$ is the peak of $\tilde{M}(t)$ during the excursion
minus the threshold. Only positive excursions, i.e., in the load-increasing direction, are
considered, and the same threshold is applied to the ST-Super-Kaimal and Kaimal realizations
of each identically seeded pair. Fig.~\ref {fig:extreme_loads_method} shows a typical example of this local extreme extraction for the tower-base fore-aft moment: Here, outlier detection identifies events larger than $3\sigma_\mathrm{K}$ in the poor wavelet transform of the original load time series signal in panel (b). For this wind field realization, the ST-Super-Kaimal model (256 outliers) exhibits 149 more outliers than the Kaimal model (107 outliers). The first visible cluster of ST-Super-Kaimal outliers appears at $t \approx 160$ s. Here, the inflow wind speed in the Kaimal field remains roughly at rated wind speed (11.4 m/s), whereas ST-Super-Kaimal shows bursty excursions above this threshold (c), at which point pitch control should engage~\cite{bak2013description}. This could point to interactions of the intermittent inflow with the turbine's pitch controller slightly above rated. It is also striking that the outliers in the ST-Super-Kaimal load time series do not necessarily coincide with the intermittent inflow fluctuations shown in panel (d). For instance, the most prominent inflow burst at $t\approx 530$\,s in (d) leaves hardly any trace in (a). This is because panel (d) shows the wind speed at a single point, the hub, whereas the tower-base fore-aft moment responds to the thrust integrated over the entire rotor disc. A burst that is spatially localized near the hub covers only a small fraction of the rotor area and is averaged out, while bursts elsewhere in the rotor plane, invisible at the hub, can still produce load outliers as the blades sweep through them.
To further quantify these extreme loads statistically, we determined the distribution of the number of outliers for the tower-base fore-aft moment and blade-root flapwise moment across all 100 wind field realizations (Fig.~\ref{fig:extreme_loads_pdf}). The distribution of ST-Super-Kaimal outliers (blue) is clearly shifted to the right compared to that of ordinary Kaimal outliers. This effect is more pronounced for the tower-base fore-aft moment in Fig.~\ref{fig:extreme_loads_pdf}(a) than for the blade-root flapwise moment (b). 
Using the ratio of mean number of outliers as an indicator of the increase in extreme loading for the ST-Super-Kaimal relative to Kaimal, we obtain $33$\% for the tower-base fore-aft moment and $19$\% for the blade-root flapwise moment. 

To assess whether these findings hold beyond a single operating point, Supplementary Fig.~5 summarizes the increase in extreme-loading frequency, the time scale $\tau_c$ at which intermittency in the corresponding load time series sets in, and the intermittency coefficient $\mu$. For the blade-root flapwise moment, $\tau_c$ decreases with increasing wind speed and follows the $T_{\textrm{rot}}/2$ curve obtained from the turbines' rotational frequencies fairly well, whereas the remaining load channels have smaller $\tau_c$. Furthermore, the ST-Super-Kaimal inflow produces more load events than the Kaimal inflow in all four load channels and at all wind speeds (Supplementary Fig.~5(c)). Averaged over wind speed, the increase amounts to approximately 29 \, \% for the fore-aft tower-base, 24 \, 
\% for the side-side of the tower-base and 20 \, \% for the flapwise moment of the blade-root, with a maximum of approximately 40 \, \% for the fore-aft tower-base moment at 13 m /s. The
gravity-dominated blade-root edgewise moment is least affected (about 13\,\% on average).
\begin{figure}[htbp]
    \centering
    \begin{subfigure}{.48\linewidth}
        \includegraphics[width=\linewidth]{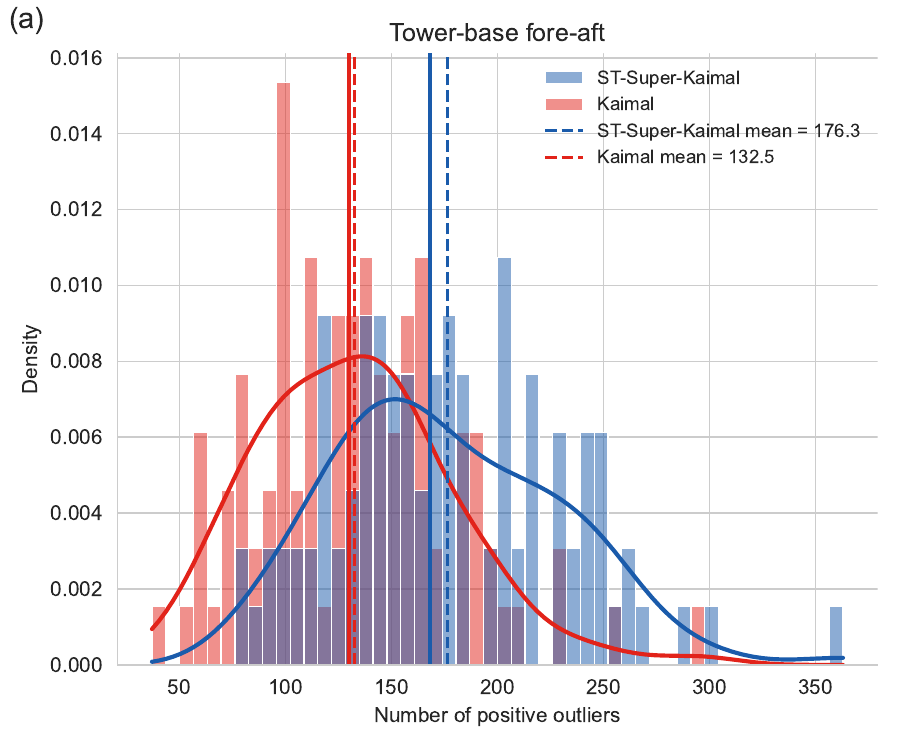}
    \end{subfigure}\hfill
    \begin{subfigure}{.48\linewidth}
        \includegraphics[width=\linewidth]{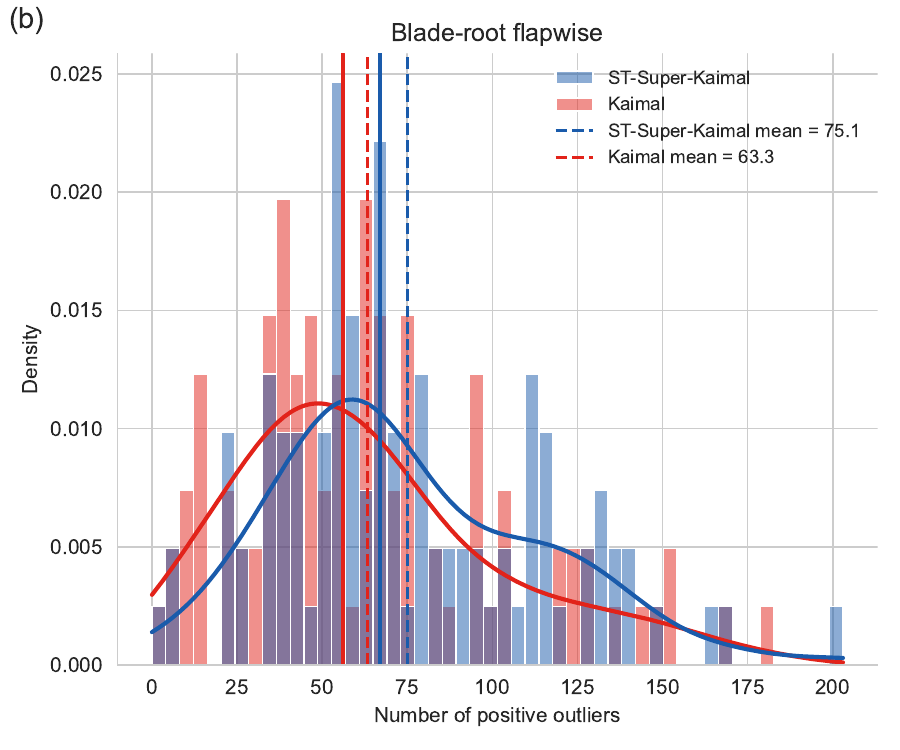}
    \end{subfigure}
    \caption{Probability density functions of extreme loads (characterized by outlier statistics) for (a) tower-base fore-aft and (b) blade-root flapwise moments. The dashed vertical lines indicate the mean number of outliers of a single 10 min realization whereas the solid vertical lines show the median value.}
    \label{fig:extreme_loads_pdf}
\end{figure}

\subsection*{Comparing persistence of intermittency in turbine loads to changes in turbulence intensity and design load cases}
\label{sec:TI}
\begin{figure}[htbp]
    \centering
    \begin{subfigure}{.98\linewidth}
        \includegraphics[width=\linewidth]{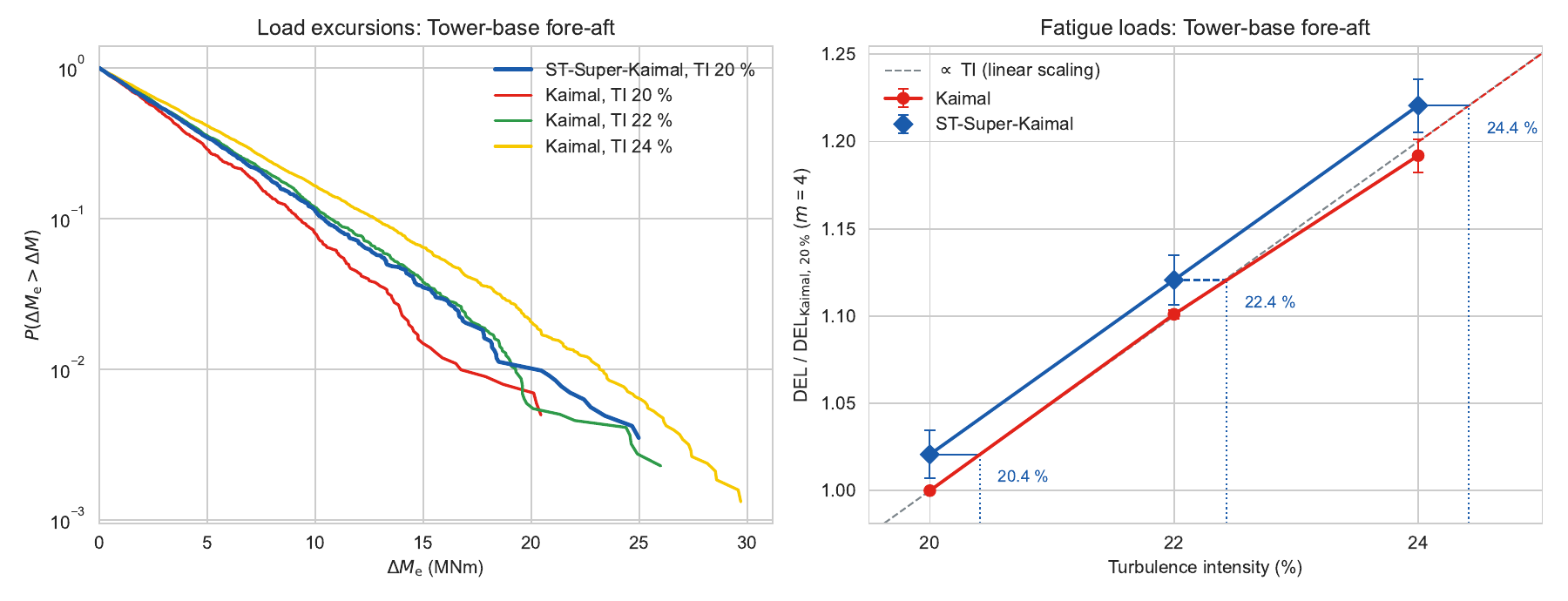}
    \end{subfigure}\hfill
    \caption{Short-lived load extremes versus fatigue loads of the tower-base
fore-aft moment at $V_{hub} = 15$ m/s.
(a) Exceedance probability $P(\Delta M_e > \Delta M)$ of the excess of
load events above the threshold, i.e., the peak of each event minus the
threshold, where events are excursions of the filtered load $\tilde M(t)$
above a fixed threshold of three standard deviations of the Kaimal signal at
TI\,=\,20\,\%. Shown are ST-Super-Kaimal inflow at TI\,=\,20\,\% and Kaimal
inflow at TI\,=\,20, 22 and 24\,\%.
(b) Damage-equivalent load ($m = 4$) versus turbulence intensity for Kaimal
(red) and ST-Super-Kaimal (blue) inflow; error bars denote two standard
errors, and the dashed line indicates linear scaling with TI. Interpolating
the Kaimal DELs, the fatigue loads under intermittent inflow correspond to a
turbulence intensity of 20.4\,\% whereas the excess distribution in (a)
corresponds to about 22\,\%. The increase is the same at higher turbulence intensities (22\% and 24\%).}
    \label{fig:excess_ti}
\end{figure}

In this section, we address the question of how the excess extreme loads in Fig.~\ref{fig:extreme_loads_pdf}  can be reproduced by increasing the turbulence intensity within the normal turbulence models recommended by the IEC 61400-1. The standard defines the standard deviation of the $u$-component as $\sigma_u = I_{ref}(0.75 V_{hub}+b)$, where $b=5.6$ m/s and $I_{ref}$ defines the turbulence categories
A+, A, B and C as $I_{ref}=0.18, 0.16, 0.14$, and $0.12$. At $V_{hub} = 15$ m/s, this corresponds to
turbulence intensities of $20.2\%$, $18.0\%$, $15.7\%$ and $13.5\%$, so that adjacent
categories differ by about two percentage points and our baseline of $20\%$
corresponds to category A+. To this end, we generated Kaimal wind fields with turbulence intensities of $22\%$ and $24\%$ and compared them with the $20\%$ baseline. Fig.~\ref{fig:excess_ti}(a) depicts the exceedance probability $P(\Delta M_e > \Delta M)$ of the excess of
load events above the threshold defined in the previous section for the tower-base fore-aft moment. The ST-Super-Kaimal model (blue) at $20\%$ turbulence intensity shows pronounced power-law behavior in the exceedance probability, while the corresponding IEC-Kaimal model (red) underestimates the probability of large excursions. Increasing the turbulence intensity of the Kaimal model from $20\%$ to $22\%$ approximately reproduces the excursion statistics of the
ST-Super-Kaimal model. In contrast, the ST-Super-Kaimal damage-equivalent loads in
Fig.~\ref{fig:excess_ti}(b) correspond to a Kaimal turbulence intensity of only about
$20.4 \%$, and the increase seems to be independent of turbulence intensity, i.e., it is the same at 22\% and 24\% turbulence intensity. Therefore, within the framework of IEC 61400-1, the large load excursions of 
intermittent inflow correspond to raising the turbulence category by one, while
fatigue loads remain within the same category. Since our baseline already corresponds
to category A+, the equivalent Gaussian inflow lies beyond the most turbulent
category defined by the standard.

\section*{Discussion}

We have extended the Kaimal model of IEC 61400-1 to a spatiotemporal
superstatistical Kaimal wind field that exhibits small-scale intermittency in time
and across the rotor plane while matching the second-order statistics that fully characterize the original Kaimal wind fields. Since both fields are generated from the same underlying random phases, differences in the aeroelastic response of the DTU 10 \,MW reference
turbine can be attributed solely to intermittency.

The turbine responds to intermittent inflow in a scale-selective way: Mean
operating quantities and mean loads are unchanged, and damage-equivalent loads
increase by only 1--2 \, \%, which is consistent with Berg et al.~\cite{berg2016gaussian}. 
Due to the W\"ohler exponent, however,
these small DEL increases still translate into 4--8\% more accumulated damage
for steel components and up to 20\,\% for the composite blade root, which is
not negligible over a 20--30-year design life.

Furthermore, the load time series retain the non-Gaussian signature of the inflow below
$\tau_c \approx 2$--$3$\,s, and short, intense load events become markedly more frequent:
averaged over wind speed, by about 29\,\% for the tower-base fore-aft moment and 20\,\%
for the blade-root flapwise moment, and by up to 40\,\% for the tower-base fore-aft
moment. Our study showed that while the current design standard seems adequate for estimating damage equivalent loads, with errors that largely stay within the error due to seed-to-seed variability, it chiefly underestimates the frequency of large load events. This might cause systematic underestimation of extreme loads, as these events enter the ultimate-load design through the extrapolation of load extremes under
normal turbulence (see design load case DLC 1.1 in~\cite{iec2019wind}). Reproducing the exceedance probability of the
non-Gaussian model in Fig.~\ref{fig:excess_ti}(a) requires raising the turbulence
intensity of the IEC 61400-1 Kaimal model by one full turbulence category. Since the
categories characterize the inflow solely through its turbulence intensity, they cannot
account for this effect: the extrapolated 50-year loads are biased low before any partial safety factor is applied. Moreover, since our inflow at $V_{hub} = 15$ m/s and 20\,\%
turbulence intensity already corresponds to category A+, no higher category is available
to compensate for this effect. Because the superstatistical extension preserves spectra, coherences and
hence fatigue loads, it could replace the Gaussian inflow in DLC~1.1 without affecting
established fatigue design practice. Whether the effect is design-driving depends on
the component, since ultimate loads are often governed by DLC~1.3, and our
results, obtained for a single wind speed and strongly intermittent inflow, represent an
upper estimate.

The confinement of intermittency to these time scales can be largely attributed to
the rotational sampling of the turbine blades combined with the rapid exponential decay in the IEC 61400-1 coherence function (see Eq. (\ref{eq:kaimal_coh})), which implies that the signature of intermittency is lost after roughly half a turbine revolution $\tau^\ast \approx \pi/\Omega$. It will be a task for future
research to determine whether intermittency persists in the rotating frame of real-world inflow measurements~\cite{pedersen2017using} at larger time scales. Empirically, intermittency in the Eulerian frame also persists at much larger lengths and time scales~\cite{Friedrich:2022aa} than we can currently simulate. Consequently, it would be desirable to impose Eulerian intermittency that is more robust to the rotational sampling effected by the turbine. 
Nonetheless, since $\tau^\ast$ grows as rotor speed decreases, larger and
slower rotors are expected to retain intermittent features over a wider range
of time scales, making this effect increasingly relevant for future turbines.

Future work will be devoted to simulations with additional reference turbines and
controllers, including larger rotors, and to calibrating the intermittency coefficient
$\mu$ against measurements at specific sites, which would connect the results to real
operating conditions. We emphasize that our choice of $\mu = 0.34$ should be regarded
as an upper bound for the effects reported here. Therefore, systematic sensitivity studies with
respect to both $\mu$ and turbulence intensity are needed, especially since
 Fig.~\ref{fig:excess_ti}(b) shows that fatigue loads respond strongly to changes in
turbulence intensity. To make such studies part of routine load assessments, the
superstatistical extension should be integrated into the inflow generators of standard
aeroelastic tools, such as the Mann turbulence generator used with HAWC2 or TurbSim for
OpenFAST. While both codes already read full-field turbulence boxes, so that intermittent inflow can be used without modification, their aerodynamic sub-models, i.e., blade-element
momentum theory with annulus-averaged induction, dynamic inflow and dynamic stall, have
been developed and validated for Gaussian inflow characterized by its turbulence
intensity. Capturing the effect of $\mu$ as reliably as that of the turbulence intensity may therefore require adapting these sub-models, guided by comparisons with
higher-fidelity aerodynamic methods such as free-vortex or actuator-line simulations. 

Beyond wind energy, the approach offers a general way to generate intermittent random
fields with prescribed spectra and correlations, which could replace Gaussian surrogates
for other turbulent or multiscale systems, such as oceanic flows or turbulence in the
solar wind and the interstellar medium~\cite{BECK2003267,schlegel2020interpolation}. From this modeling point of view, extending the superstatistical fields to incorporate odd-order moments (e.g., the skewness of velocity fluctuations) or other types of multifractal behavior~\cite{warnecke2026ensemble} would allow assessment of how different non-Gaussianity affects turbine loads. Finally, it would be desirable to extend the non-Gaussian inflow model to wake conditions, for which recent lidar measurements behind a wind turbine have revealed a strongly inhomogeneous, clustered spatial organization of the flow that differs markedly from the free-stream inflow~\cite{lengyel2025spatial}. In current design practice, wake effects enter only through an effective turbulence intensity, so that the same limitation to purely second-order
statistical quantities applies.

\section*{Methods}

\subsection*{Kaimal model and its superstatistical extension}
\label{app:methods}
The IEC 61400-1~\cite{iec2019wind} distinguishes between two turbulence models: the Mann model of turbulent inflow~\cite{MANN1998269} and the Kaimal model with a coherence model due to Davenport~\cite{veers1984modeling,thedin2022investigations}. Both models are based on Gaussian random fields and are therefore entirely characterized by the mean wind speed at hub height $V_{hub}$ and the correlation tensor
\begin{equation}
	\mathcal{C}_{\alpha \beta}({\bf x};{\bf x}')= \left \langle u_{\alpha}({\bf x}) u_{\beta}({\bf x}') \right \rangle\;.
	\label{eq:corr_tensor}
\end{equation}
Here, the coordinate system ${\bf x}=[x,y,z]$ of the wind field box can be converted to a time domain if the mean wind speed is oriented in the $x$-direction by Taylor's hypothesis $x=V_{hub}t$, which implies that the $y-z$-plane coincides with the rotor plane. Furthermore, the indices $\alpha$ and $\beta$ denote the velocity components $u_1=u$,  $u_2=v$, and  $u_3=w$.  

The Kaimal model in the IEC 61400-1 defines the correlation tensor in terms of the single-sided Fourier transform $\hat u_{\alpha}(f, y,z) = \int \textrm{d}t e^{-2 \pi i f t} u_{\alpha}(t, y,z)$ as 
\begin{equation}
	\mathcal{C}_{\alpha \beta}\left(f,r\right) = \int \textrm{d}\tau e^{-2 \pi i f \tau} \underbrace{\left \langle u_{\alpha}(t,y,z) u_{\beta}(t+\tau, y', z') \right \rangle}_{\mathcal{C}_{\alpha \beta}(t,y,z; t+\tau, y', z')}= \left \langle \hat u_{\alpha}(f, y,z) \hat u_{\beta}(-f, y',z') \right \rangle \;.
\end{equation}

The latter tensor is further defined as
\begin{equation}
 \mathcal{\hat C}_{\alpha \beta}(f,r)= \kappa(f,r) \sqrt{E_{\alpha}(f) E_{\beta}(f)} \delta_{\alpha \beta}
\end{equation}
where temporal correlations in the Kaimal model are assumed to be governed by the component spectral densities
\begin{equation}
	E_{\alpha}(f) = \left \langle \hat u_{\alpha}(f, y, z) \hat u_{\alpha}(-f, y, z) \right \rangle =\sigma_{\alpha}^2 \frac{4 L_{\alpha}/V_{hub}}{(1+6 f L_{\alpha}/V_{hub} )^{5/3}} \;,
	\label{eq:kaimal_spec}
\end{equation}
and spatial correlations obey the coherence model
\begin{equation}
	\kappa(f,r) = \exp\left[-a r \sqrt{\left(\frac{f}{V_{hub}}\right)^2+\left(\frac{b}{L_c}\right)^2}\right] \;
	\label{eq:kaimal_coh}
\end{equation}
where the IEC 61400-1~\cite{iec2019wind} suggests the parameters $a=12$ and $b=0.12$. Furthermore, $r=\sqrt{(y-y')^2+(z-z')^2}$ denotes the spatial separation between two
points in the rotor plane. The Kaimal model is thus fully specified by four parameters:
the standard deviations $\sigma_\alpha = [\sigma_1, 0.8\,\sigma_1, 0.5\,\sigma_1]$ of the
three velocity components and the integral length scales $L_\alpha$, which determine the
temporal correlations through the spectra (\ref{eq:kaimal_spec}); the coherence length $L_c$, which
determines the spatial correlations in the rotor plane through the coherence (\ref{eq:kaimal_coh}); and the
mean hub-height velocity $V_{hub}$, which enters both. Furthermore, the Kronecker delta $\delta_{\alpha \beta}$ is 1 if $\alpha=\beta$ and 0 otherwise, indicating that the components of the wind field are statistically independent and imply a compressible velocity field, which is not the case in the incompressible Mann model.

Next, we will extend the Kaimal model to a superstatistical wind field model. It must be stressed that this procedure is not restricted to this particular wind field model but can also be applied to \textit{any} other Gaussian wind field, e.g., the Mann model. Thus, each ``standard IEC'' wind field model admits a superstatistical extension, making this methodology particularly valuable for directly comparing the statistical significance of gusts on fatigue loads. The basic idea of superstatistics~\cite{BECK2003267} is to consider a family of covariances $\mathcal{C}_{\xi,\alpha \beta}({\bf x};{\bf x}')$ that can be obtained from Eq. (\ref{eq:corr_tensor}) by a suitable re-parametrization of the scale separations $|{\bf x}-{\bf x}'|$. The multi-point superstatistics~\cite{Friedrich:2022aa,Friedrich_2021} is then determined as \textit{superposition} of multivariate Gaussian statistics with covariances $\mathcal{C}_{\xi,\alpha \beta}(\mathbf{x};\mathbf{x}')$, each weighted by the distribution $g(\xi)$ as
\begin{equation}
	f_n({\bf u}_1, {\bf x}_1; \ldots ; {\bf u}_n, {\bf x}_n)= \int \textrm{d}\xi g(\xi)\frac{1}{\sqrt{(2 \pi)^{3n} \det \mathcal{C}_{\xi}}}\exp \left [-\frac{1}{2} \sum_{\substack{\alpha,\beta\\ i,j}} u_{\alpha i}\mathcal{C}_{\xi,\alpha \beta}(\mathbf{x}_i;\mathbf{x}_j)^{-1} u_{\beta j} \right]\;,
	\label{eq:n-point}
\end{equation}
where $g(\xi)$ is chosen as a lognormal distribution. 
In the Kaimal model, the most obvious superstatistical extension is to parametrize the covariances (\ref{eq:corr_tensor}) in the temporal domain by changing the spectrum. To this end, we consider the 
inverse Fourier transform of the Kaimal spectrum
\begin{equation}
C_{\alpha}(\tau)=	\int \textrm{d}f e^{2\pi i f \tau}  E_{\alpha}(f)
\label{eq:c_alpha_tau}
\end{equation}
and subsequently replace the temporal scale $\tau$ by 
\begin{equation}
	\tau_\xi (\tau)= \xi^{\sqrt{\mu \ln \frac{\tilde T}{\tau+\tau_\eta}}} \left(\frac{\tau+\tau_\eta}{\tilde T} \right)^{\mu \gamma} \tau\;.
	\label{eq:tau_xi}
\end{equation}
As listed in Table~\ref{tab:superstat_kaimal}, this corresponds to a temporal, or T-Super-Kaimal, wind field.  Similarly, we could also replace the spatial separations $r$ in the coherences (\ref{eq:kaimal_coh}),
\begin{equation}
	r_{\xi} (r)= \xi^{\sqrt{\mu \ln \frac{\tilde L}{r+\eta}}} \left(\frac{r+\eta}{\tilde L} \right)^{\mu \gamma} r\;.
	\label{eq:r_xi}
\end{equation}
 which would imply a spatial or S-Super-Kaimal wind field.  
\begin{table}[]
    \centering
    \begin{tabular}{l c c c c}
    \hline
       Model   &  Kaimal & T-Super-Kaimal & S-Super-Kaimal & ST-Super-Kaimal\\
       \hline
       Spectral power density & $\hat C_{\alpha \beta}(f)$  &  $\hat C_{
       {\xi}, \alpha \beta}(f)$ & $\hat C_{\alpha \beta}(f)$ & $\hat C_{{\xi}
       , \alpha \beta}(f)$\\
        Coherences & $ \kappa_{\alpha \beta} (r,f)$ & $\kappa_{\alpha \beta} (r,f)$ & $\kappa_{{\xi}, \alpha \beta} (r,f)$ & $\kappa_{{\xi},\alpha \beta} (r,f)$\\
        Re-parametrisation & $\tau, r$ &  $\tau_{{\xi}}, r$ & $\tau, r_{{\xi}}$  & $\tau_{{\xi}
       }, r_{{\xi}}$ \\
        Non-Gaussianity & - & Time & Space (rotor-plane) & Time and Space (rotor-plane)\\ \hline
         \end{tabular}
    \caption{Different versions of the Kaimal model within the superstatistical extension depending on the temporal (\ref{eq:tau_xi}) and spatial (\ref{eq:r_xi}) rescaling: original IEC Kaimal model (Kaimal), temporal superstatistical Kaimal model (T-Super-Kaimal), spatial superstatistical Kaimal model (S-Super-Kaimal), and spatiotemporal superstatistical Kaimal model (ST-Super-Kaimal).}
    \label{tab:superstat_kaimal}
\end{table}
In principle, coherences also depend on time, but to generate spatiotemporal ST-Super-Kaimal wind fields (see Table~\ref{tab:superstat_kaimal}), we neglect this dependence for computational efficiency. 

As mentioned in the introduction, other wind-field models~\cite{kleinhans2007continuous,kleinhans2009synthetic,Gontier_2007,yassin2021applying} introduced non-Gaussianity only in time and applied intermittency corrections to second-order statistics. In the following, we demonstrate that our approach can generate wind fields with intermittency while preserving second-order statistics, e.g., kinetic energy spectra or coherences.
In the original work~\cite{Friedrich:2022aa}, small-scale intermittency followed the K62 model of turbulence~\cite{Oboukhov1962,Kolmogorov1962}. This model affects second-order statistical quantities such as the energy spectrum $E_{\alpha}(f)$ or the so-called second-order structure function, which can be shown on the basis of the longitudinal $n$-th-order structure function (see Supplementary Note~1)
\begin{equation}
	S_n(\tau) = \left \langle [u(t+\tau,y,z) - u(t,y,z)]^n \right \rangle \sim \tau^{\zeta_n}\; \;, \textrm{where} \;\;\zeta_n = \frac{n}{3} + \mu \left[\frac{\gamma n}{3}- \frac{n^2}{18} \right] \;\; \textrm{for}\;\; \tau \ll \frac{L_u}{V_{hub}}.
	\label{eq:struc}
\end{equation}
Here, the scaling exponent $\zeta_n$ in the original K62 model is fixed by $\gamma=1/2$ to satisfy the third-order structure function condition, derived under the assumption of homogeneity, isotropy, and stationarity from the Navier-Stokes equation~\cite{Faust2015}, as $\zeta_3=1$. This implies intermittency corrections to second-order statistical quantities as $S_2(\tau)\sim \tau^{2/3+\mu/9 }$ or $E(f) \sim f^{-5/3-\mu/9}$. Since the superstatistical approach so far cannot produce any odd-order moments, such as the skewness of the increment distribution (i.e., $S_3(\tau)$ is strictly zero), we change the K62 model to $\gamma = 1/3$, which leaves second-order statistical quantities unaffected. Similarly, we can control intermittency corrections to the coherences by setting $\gamma=1/2$ in Eq. (\ref{eq:r_xi}), which is further discussed in Supplementary Note~1.

Nonetheless, due to the approximate nature of the sampling algorithm for the superstatistical fields proposed in~\cite{Friedrich:2022aa} and summarized below, we observe slight deviations in second-order statistical quantities. We mitigate these deviations by imposing an acceptance-rejection criterion that bounds the error between the second-order statistical quantities of the Kaimal and ST-Super-Kaimal wind fields, as described below.    

\subsection*{Sampling algorithm for superstatistical wind fields}
\label{app:sampling}
Sampling directly from the joint multipoint probability density function (\ref{eq:n-point}) would require
Markov-chain Monte Carlo methods and the full covariance matrix of all grid
points. We instead use the algorithm of Friedrich et al.~\cite{Friedrich:2022aa},
which exploits the structure of Eq. (\ref{eq:n-point}) as a Gaussian scale
mixture. A family of Gaussian fields $\mathbf{u}(\xi,\mathbf{x})$, all driven
by the same noise, is generated in Fourier space, with $\xi$ acting as an
additional coordinate. The mixture is then realized by assigning a value of
$\xi$ to each grid point. The procedure is illustrated in Supplementary Fig.~4 and consists of four steps.

\paragraph{(i) Discretization of the mixing parameter.}
We draw $N_\xi$ values from the lognormal distribution
\begin{equation}
	g(\xi)= \frac{1}{\sqrt{2 \pi}\xi}e^{-\frac{[\ln \xi]^2}{2}}
	\label{eq:g_xi}
\end{equation}
and sort
them in ascending order, $\xi_1<\xi_2<\dots<\xi_{N_\xi}$ (here
$N_\xi=100)\,$.
Because of the sorting, neighboring indices correspond to similar
covariances.

\paragraph{(ii) Gaussian fields with identical random phases.}
A single realization of white noise in Fourier space $\hat w_\beta(\mathbf{k})$ is
generated. For each $\xi_i$, we compute the energy spectrum $E_{\xi_i, \alpha}(k)$
of the correlation tensor $C_{\xi_i,\alpha\beta}$ in Eq. (\ref{eq:corr_tensor}) and set
\begin{equation}
  \hat u_\alpha(\xi_i,\mathbf{k})
  = \left[\frac{E_{\xi_i, \alpha}(k)}{4\pi k^2}\right]^{1/2}
   \hat w_\beta(\mathbf{k}),
  \qquad
  \label{eq:synthesis}
\end{equation}
up to grid-dependent normalization, and an inverse FFT yields
$\mathbf{u}(\xi_i,\mathbf{x})$, where we use the same noise for all $\xi_i$. The members then differ only in their spectral weights, so they
are strongly correlated with each other and share the same large-scale
structures (Supplementary Fig.~4a--c). All members also have the same
variance $u_\mathrm{rms}^2$, but differ in correlation length, which
decreases with increasing $\xi$ (Supplementary Fig.~4e).

\paragraph{(iii) Index mask.}
An integer-valued field $i(\mathbf{x})\in\{1,\dots,N_\xi\}$ determines which
member is used at each grid point. It must satisfy two conditions. First,
its one-point distribution must be uniform on $\{1,\dots,N_\xi\}$, so that
$\xi(\mathbf{x})=\xi_{i(\mathbf{x})}$ is distributed according to
the lognormal distribution (\ref{eq:g_xi}) . Second, it must be spatially correlated, so that
neighboring points receive similar values of $\xi$. Abrupt jumps in $\xi$
would introduce spurious small-scale fluctuations and drive the increment
statistics towards fractional Gaussian noise \cite{Friedrich:2022aa}.
We obtain such a mask from an auxiliary independent Gaussian random field
$z(\mathbf{x})$ with unit variance and correlation length $\ell_\xi$ via the
 integral probability transform,
$i(\mathbf{x})=\lceil N_\xi\,\Phi(z(\mathbf{x}))\rceil$, where $\Phi$ is the
standard normal cumulative distribution function (Supplementary Figure~4f).

\paragraph{(iv) Scale mixing.}
The superstatistical field is assembled point-wise,
\begin{equation}
  \mathbf{u}(\mathbf{x})=\mathbf{u}\big(\xi_{i(\mathbf{x})},\mathbf{x}\big)
  \label{eq:mixing}
\end{equation}
(Supplementary Fig.~4g). This step selects
members rather than averaging them: all members are linear functionals of
the same Gaussian noise, so an average over $\xi$ would again be Gaussian.
The construction rests on the equivalence between the ensemble average over
$\xi$ in Eq. (\ref{eq:n-point}) and the spatial average over reference points
$\mathbf{x}$ that is used to estimate correlation and structure functions
from a realisation \cite{Friedrich:2022aa}. Because all members share
the same variance, the single-point statistics remain Gaussian. The local
correlation length, and with it the local amplitude of small-scale
increments, varies across the field according to the mask. This produces
increment PDFs whose tails grow heavier towards small scales
(Supplementary Fig.~4h).

\paragraph{Gaussian reference fields.}
For each superstatistical realization we generate a Gaussian counterpart
from the same noise $\hat w_\beta(\mathbf{k})$. It uses
Eq.~\eqref{eq:synthesis} with the spectrum of the mixture-averaged
correlation $\overline{C}_{\alpha\beta}(\mathbf{r})=\int_0^\infty
\mathrm{d}\xi\,g(\xi)\,C_{\xi,\alpha\beta}(\mathbf{r})$ (Supplementary Fig.~4d,e). The two fields then share their
two-point correlations, spectra and large-scale structures, and differ only
in higher-order statistics. Differences in the resulting turbine loads can
therefore be attributed to intermittency alone.

\paragraph{Computational cost.}
The algorithm requires $N_\xi$ inverse FFTs of size $N$, the number of grid
points, i.e., $\mathcal{O}(N_\xi N\log N)$ operations per velocity component,
plus one additional inverse FFT for the Gaussian reference field. Each member
is only needed where $i(\mathbf{x})=i$, so the members can be computed
sequentially and discarded. Memory requirements therefore stay at
$\mathcal{O}(N)$, comparable to the Mann model~\cite{MANN1998269}, while the
computational cost exceeds that of a single Gaussian field by a factor of
approximately $N_\xi$, and further by the inverse acceptance rate of the
rejection sampling described below. If required, the fields can
additionally be constrained on point-wise measurements by applying a Gaussian
bridge construction~\cite{friedrich2020stochastic} to each member before the mixing
step~\cite{Friedrich:2022aa}.

\subsection*{Acceptance--rejection criterion}
\label{app:qc}
Because the sampling algorithm is approximate, individual ST-Super-Kaimal
realizations deviate slightly in their second-order statistics. Each
ST-Super-Kaimal field is generated together with a Gaussian Kaimal field from
the same random Fourier phases, so that both members of a pair share the same
large-scale structure and differ only through the superstatistical
re-parametrization. A pair is accepted only if it meets two criteria. First,
the second-order structure functions $S_2(\tau)$ of both fields, averaged over
all grid points, agree within a mean relative deviation of
\begin{equation}
	\epsilon_{SF} = \frac{1}{N_\tau}\sum_{k=1}^{N_\tau}
	\frac{\left|S_2^{\mathrm{ST}}(\tau_k) - S_2^{\mathrm{K}}(\tau_k)\right|}
	{S_2^{\mathrm{ST}}(\tau_k)} < 0.045\;,
\end{equation}
evaluated at $N_\tau \approx 40$ logarithmically spaced lags $\tau_k$ between
approximately $2\Delta t$ and $2000\Delta t$. Second, the magnitude coherences
$|\kappa(f,r)|$, estimated by averaging over all point pairs with separation
$r$ in the rotor plane, agree within a mean absolute deviation of
\begin{equation}
	\varepsilon_{\kappa} = \frac{1}{N_r}\sum_{r}
	\left| \kappa^{\mathrm{ST}}(f_0,r) - \kappa^{\mathrm{K}}(f_0,r) \right|
	< 0.05\;, \qquad f_0 = 0.01\,\mathrm{Hz}\;.
\end{equation}
Pairs violating either criterion are discarded and regenerated. The procedure
is applied separately to each velocity component.

\subsection*{Aeroelastic simulations}
We performed aeroelastic simulations using the 2nd Generation Horizontal Axis Wind Turbine Simulation Code (HAWC2) maintained by the Technical University of Denmark (DTU). The turbine model is the DTU 10-MW Reference Wind Turbine~\cite{bak2013description} with a rated power of 10 MW, a rotor diameter of 178.3 m, and a rated wind speed of 11.4 m/s. The standard DTU Wind Energy Controller 
 was used for pitch and torque control with the current advanced gain-scheduled regulation routine 
 , alongside the standard actuator/sensor DLL chain (generator-converter servo, mechanical brake, pitch actuator with rate/travel limits, tower-blade clearance monitor). Furthermore, we deployed a lagged dynamic stall model 
 in favor of a quasi-steady model. We chose a simulation time step of $dt=0.01$ s to ensure numerical stability of the Newmark scheme and to resolve all relevant tower and blade excitation modes. We must emphasize that this implies temporal interpolation of the turbulent wind fields that were generated with $dt\approx 0.08$ s.
 
 Both ST-Super-Kaimal and Kaimal wind fields were generated for wind speeds between 6 to 16 m/s with a constant turbulent intensity (TI) of 20\% and identical seeds using the quality control for second-order statistical quantities described above. 
 The TI of 20\,\% corresponds to the normal turbulence model of IEC 61400-1 for
turbulence category A ($I_{\mathrm{ref}} = 0.16$) at the rated wind speed of
the DTU 10\,MW turbine (11.4\,m\,s$^{-1}$); unlike the normal turbulence model,
in which TI decreases with wind speed, we keep it constant to ensure
comparability across wind speeds.
 
Each simulation lasts 600 s; we discard the first 50 s (start-up transient), leaving 550 s for evaluation with a 0.01 s time step. For each wind speed, we generate 100 realizations.

\printbibliography[title={References}]

@techreport{iec2019wind,
  author      = {{International Electrotechnical Commission}},
  title       = {Wind energy generation systems -- Part 1: Design requirements},
  institution = {International Electrotechnical Commission},
  address     = {Geneva, Switzerland},
  type        = {International Standard},
  number      = {IEC 61400-1:2019, Edition 4.0},
  year        = {2019}
}

@article{pedersen2017using,
  title={Using wind speed from a blade-mounted flow sensor for power and load assessment on modern wind turbines},
  author={Pedersen, Mads M and Larsen, Torben J and Madsen, Helge Aa and Larsen, Gunner Chr},
  journal={Wind Energy Science},
  volume={2},
  number={2},
  pages={547--567},
  year={2017},
  publisher={Copernicus Publications, G{\"o}ttingen, Germany}
}

@article{lengyel2024python,
	author = {Lengyel, Janka and S{\'e}m{\'e}curbe, Fran{\c{c}}ois and Roux, St{\'e}phane G},
	journal = {Environment and Planning B: Urban Analytics and City Science},
	number = {3},
	pages = {778--787},
	publisher = {SAGE Publications, Sage UK: London, England},
	title = {A Python package for the local multiscale analysis of spatial point processes (LomPy)},
	volume = {51},
	year = {2024}}

@article{kristensen1982model,
	author = {Kristensen, Leif and Frandsen, Sten},
	journal = {Journal of Wind Engineering and Industrial Aerodynamics},
	number = {2},
	pages = {249--262},
	publisher = {Elsevier},
	title = {Model for power spectra of the blade of a wind turbine measured from the moving frame of reference},
	volume = {10},
	year = {1982}}

@article{rybchuk2026iea,
	author = {Rybchuk, Alex and Asmuth, Henrik and Haghshenas, Armin and Hannesd{\'o}ttir, {\'A}sta and Friedrich, Jan and Liew, Jaime and Rinker, Jennifer M and Houck, Daniel R and Thedin, Regis and Moriarty, Patrick},
	journal = {Wind Energy Science Discussions},
	pages = {1--42},
	publisher = {G{\"o}ttingen, Germany},
	title = {The IEA Wind Task 57 inflow reconstruction benchmark for a single turbine in simple terrain: real-world and synthetic case studies},
	volume = {2026},
	year = {2026}}

@article{houck2026wind,
	author = {Houck, Daniel and Brown, Ken and deVelder, Nathaniel and Herges, Tommy and Anwaar-Maximo, Danial and Doubrawa, Paula and Kelley, Chris},
	journal = {Wind Energy},
	number = {5},
	pages = {e70120},
	publisher = {Wiley Online Library},
	title = {Wind Turbine Model Validation Is Improved by High-Resolution, Measurement-Derived Inflows},
	volume = {29},
	year = {2026}}

@article{liverud2025investigation,
	author = {Liverud Krathe, Veronica and Jonkman, Jason and Gebel, Jakob and Rivera-Arreba, Irene and Nejad, Amir R and Bachynski-Poli{\'c}, Erin E},
	journal = {Wind Energy},
	number = {3},
	pages = {e70005},
	publisher = {Wiley Online Library},
	title = {Investigation of main bearing fatigue estimate sensitivity to synthetic turbulence models using a novel drivetrain model implemented in OpenFAST},
	volume = {28},
	year = {2025}}

@article{wiser2021expert,
	author = {Wiser, Ryan and Rand, Joseph and Seel, Joachim and Beiter, Philipp and Baker, Erin and Lantz, Eric and Gilman, Patrick},
	journal = {Nature Energy},
	number = {5},
	pages = {555--565},
	publisher = {Nature Publishing Group UK, London},
	title = {Expert elicitation survey predicts 37\% to 49\% declines in wind energy costs by 2050},
	volume = {6},
	year = {2021}}

@article{stehly2024cost,
	author = {Stehly, Tyler and Duffy, Patrick and Hernando, D Mulas},
	journal = {National Renewable Energy Laboratory: Golden, CO, USA},
	title = {Cost of wind energy review: 2024 edition},
	year = {2024}}

@techreport{maples2013installation,
	author = {Maples, Ben and Saur, Genevieve and Hand, Maureen and Van De Pietermen, R and Obdam, T},
	institution = {National Renewable Energy Lab.(NREL), Golden, CO (United States)},
	title = {Installation, operation, and maintenance strategies to reduce the cost of offshore wind energy},
	year = {2013}}

@article{hart2020review,
	author = {Hart, Edward and Clarke, Benjamin and Nicholas, Gary and Kazemi Amiri, Abbas and Stirling, James and Carroll, James and Dwyer-Joyce, Rob and McDonald, Alasdair and Long, Hui},
	journal = {Wind Energy Science},
	number = {1},
	pages = {105--124},
	publisher = {Copernicus Publications, G{\"o}ttingen, Germany},
	title = {A review of wind turbine main bearings: design, operation, modelling, damage mechanisms and fault detection},
	volume = {5},
	year = {2020}}

@book{lesieur2005large,
	author = {Lesieur, Marcel and M{\'e}tais, Olivier and Comte, Pierre},
	publisher = {Cambridge university press},
	title = {Large-eddy simulations of turbulence},
	year = {2005}}

@article{wes-4-479-2019,
	author = {Robertson, A. N. and Shaler, K. and Sethuraman, L. and Jonkman, J.},
	doi = {10.5194/wes-4-479-2019},
	journal = {Wind Energy Science},
	number = {3},
	pages = {479--513},
	title = {Sensitivity analysis of the effect of wind characteristics and turbine properties on wind turbine loads},
	url = {https://wes.copernicus.org/articles/4/479/2019/},
	volume = {4},
	year = {2019}}

@article{wes-8-1071-2023,
	author = {Veers, P. and Bottasso, C. L. and Manuel, L. and Naughton, J. and Pao, L. and Paquette, J. and Robertson, A. and Robinson, M. and Ananthan, S. and Barlas, T. and Bianchini, A. and Bredmose, H. and Horcas, S. G. and Keller, J. and Madsen, H. A. and Manwell, J. and Moriarty, P. and Nolet, S. and Rinker, J.},
	doi = {10.5194/wes-8-1071-2023},
	journal = {Wind Energy Science},
	number = {7},
	pages = {1071--1131},
	title = {Grand challenges in the design, manufacture, and operation of future wind turbine systems},
	url = {https://wes.copernicus.org/articles/8/1071/2023/},
	volume = {8},
	year = {2023}}

@article{berg2016gaussian,
	author = {Berg, Jacob and Natarajan, Anand and Mann, Jakob and Patton, Edward G},
	journal = {Wind Energy},
	number = {11},
	pages = {1975--1989},
	publisher = {Wiley Online Library},
	title = {Gaussian vs non-Gaussian turbulence: impact on wind turbine loads},
	volume = {19},
	year = {2016}}

@article{yassin2021applying,
	author = {Yassin, Khaled and Helms, Arne and Moreno, Daniela and Kassem, Hassan and H{\"o}ning, Leo and Lukassen, Laura J},
	journal = {Wind Energy Science Discussions},
	pages = {1--29},
	publisher = {G{\"o}ttingen, Germany},
	title = {Applying a Random Time Mapping to Mann modelled turbulence for the generation of intermittent wind fields},
	volume = {2021},
	year = {2021}}

@article{kleinhans2007continuous,
	author = {Kleinhans, David and Friedrich, Rudolf},
	journal = {Physical Review E---Statistical, Nonlinear, and Soft Matter Physics},
	number = {6},
	pages = {061102},
	publisher = {APS},
	title = {Continuous-time random walks: Simulation of continuous trajectories},
	volume = {76},
	year = {2007}}

@article{bak2013description,
	author = {Bak, Christian and Zahle, Frederik and Bitsche, Robert and Kim, Taeseong and Yde, Anders and Henriksen, Lars Christian and Natarajan, Anand and Hansen, Morten},
	journal = {DTU Wind Energy Report-I-0092},
	pages = {905},
	publisher = {DTU Wind Energy},
	title = {Description of the DTU 10 MW reference wind turbine},
	volume = {5},
	year = {2013}}

@article{schlegel2020interpolation,
  author  = {Schlegel, Leander and Frie, Antonius and Eichmann, Bj{\"o}rn and
             Reichherzer, Patrick and Becker Tjus, Julia},
  title   = {{Interpolation of turbulent magnetic fields and its consequences on cosmic
             ray propagation}},
  journal = {The Astrophysical Journal},
  volume  = {889},
  number  = {2},
  pages   = {123},
  year    = {2020},
  doi     = {10.3847/1538-4357/ab643b},
  eprint  = {1907.09934},
  archivePrefix = {arXiv}
}

@article{thedin2022investigations,
	author = {Thedin, Regis and Quon, Eliot and Churchfield, Matthew and Veers, Paul},
	journal = {Wind Energy Science Discussions},
	pages = {1--20},
	publisher = {G{\"o}ttingen, Germany},
	title = {Investigations of correlation and coherence in turbulence from a large-eddy simulation},
	volume = {2022},
	year = {2022}}

@book{Faust2015,
	author = {Faust, G. and Argyris, J. and Haase, M. and Friedrich, R.},
	isbn = {9783662460412},
	publisher = {Springer},
	title = {{An Exploration of Dynamical Systems and Chaos}},
	year = {2015}}

@article{Friedrich:2022aa,
	author = {J. Friedrich and D. Moreno and M. Sinhuber and M. W\"achter and J. Peinke},
	journal = {PRX Energy},
	number = {2},
	title = {Superstatistical Wind Fields from Pointwise Atmospheric Turbulence Measurements},
	volume = {1},
	year = {2022}}

@article{Gontier_2007,
	author = {H Gontier and A P Schaffarczyk and D Kleinhans and R Friedrich},
	doi = {10.1088/1742-6596/75/1/012070},
	journal = {J. Phys. Conf. Ser.},
	month = {jul},
	pages = {012070},
	publisher = {{IOP} Publishing},
	title = {A comparison of fatigue loads of wind turbine resulting from a non-Gaussian turbulence model vs. standard ones},
	url = {https://doi.org/10.1088%2F1742-6596%2F75%2F1%2F012070},
	volume = {75},
	year = 2007}

@article{wachter2012turbulent,
	author = {W{\"a}chter, Matthias and Hei{\ss}elmann, Hendrik and H{\"o}lling, Michael and Morales, Allan and Milan, Patrick and M{\"u}cke, Tanja and Peinke, Joachim and Reinke, Nico and Rinn, Philip},
	journal = {J. Turbul.},
	number = {13},
	pages = {N26},
	publisher = {Taylor \& Francis},
	title = {The turbulent nature of the atmospheric boundary layer and its impact on the wind energy conversion process},
	year = {2012}}

@article{Friedrich_2021,
	author = {J Friedrich and J Peinke and A Pumir and R Grauer},
	journal = {J. Phys. Complexity},
	month = {oct},
	number = {4},
	pages = {045006},
	publisher = {{IOP} Publishing},
	title = {Explicit construction of joint~multipoint~statistics in complex systems},
	volume = {2},
	year = 2021}

@inproceedings{veers1984modeling,
	author = {Veers, P.},
	booktitle = {25th {S}tructures, {S}tructural {D}ynamics and {M}aterials {C}onference},
	pages = {910},
	title = {Modeling stochastic wind loads on vertical axis wind turbines},
	year = {1984}}

@article{MANN1998269,
	author = {J. Mann},
	journal = {Probabilistic Eng. Mech.},
	number = {4},
	pages = {269-282},
	title = {Wind field simulation},
	volume = {13},
	year = {1998}}

@incollection{kleinhans2009synthetic,
	author = {Kleinhans, D. and Friedrich, R. and Schaffarczyk, A. P. and Peinke, J.},
	booktitle = {Progress in Turbulence III},
	pages = {111--114},
	publisher = {Springer},
	title = {Synthetic turbulence models for wind turbine applications},
	year = {2009}}

@article{BECK2003267,
	author = {C. Beck and E.G.D. Cohen},
	doi = {https://doi.org/10.1016/S0378-4371(03)00019-0},
	issn = {0378-4371},
	journal = {Physica A},
	pages = {267-275},
	title = {Superstatistics},
	url = {https://www.sciencedirect.com/science/article/pii/S0378437103000190},
	volume = {322},
	year = {2003}}

@article{friedrich2020stochastic,
	author = {Friedrich, J. and Gallon, S. and Pumir, A. and Grauer, R.},
	journal = {Phys. Rev. Lett.},
	number = {17},
	pages = {170602},
	publisher = {APS},
	title = {Stochastic Interpolation of Sparsely Sampled Time Series via Multipoint Fractional {B}rownian Bridges},
	volume = {125},
	year = {2020}}

@book{friedrich2020non,
	author = {Friedrich, J.},
	publisher = {Springer},
	title = {Non-perturbative Methods in Statistical Descriptions of Turbulence},
	year = {2020}}

@article{Oboukhov1962,
	author = {Oboukhov, A. M.},
	journal = {J. Fluid Mech.},
	number = {8},
	pages = {77--81},
	title = {{Some specific features of atmospheric turbulence}},
	volume = {67},
	year = {1962}}

@article{Kolmogorov1962,
	author = {Kolmogorov, A. N.},
	journal = {J. Fluid Mech.},
	number = {01},
	pages = {82--85},
	title = {{A refinement of previous hypotheses concerning the local structure of turbulence in a viscous incompressible fluid at high Reynolds number}},
	volume = {13},
	year = {1962}}

@article{warnecke2026ensemble,
  title={An ensemble of Gaussian fields with multifractal statistics for turbulence},
  author={Warnecke, Mark and Bentkamp, Lukas and Apolin{\'a}rio, Gabriel B and Wilczek, Michael and Johnson, Perry},
  journal={Journal of Fluid Mechanics},
  volume={1035},
  pages={A23},
  year={2026},
  publisher={Cambridge University Press}
}

@article{lengyel2025spatial,
  title={The spatial organization of wind turbine wakes},
  author={Lengyel, Janka and Roux, St{\'e}phane G and Abry, Patrice and Wildmann, Norman and Menken, Julia and Bonin, Olivier and Friedrich, Jan},
  journal={arXiv preprint arXiv:2512.14804},
  year={2025}
}

@book{frisch:1995,
	author = {Frisch, U.},
	publisher = {Cambridge University Press},
	title = {{Turbulence}},
	year = {1995}}

\paragraph{Data availability}
The DTU 10 MW reference wind turbine model is publicly available from DTU Wind and
Energy Systems~\cite{bak2013description}. The full set of generated wind fields and load time series
is available from the corresponding author upon reasonable request.

\paragraph{Code availability}
The Python implementation of the ST-Super-Kaimal wind field generator and the
analysis scripts used in this study are available at
https://github.com/fiddir/pyforwind.
The aeroelastic simulations were performed with HAWC2 (version 13.2.0), which is
available from DTU Wind and Energy Systems under an academic license.

\paragraph{Acknowledgements}
J.F., A.S., and J.M. acknowledge funding from the European Union within the
project Atmospheric Flow, Loads and Power for Wind Energy (FLOW;
HORIZON-CL5-2021-D3-03-04, Grant No.~101084205). J.F. is grateful for funding
from the German-American Fulbright Commission (Fulbright Germany) for a research
stay at the National Laboratory of the Rockies (formerly NREL), and acknowledges
fruitful discussions there with A.~Rybchuk, N.~Hamilton, G.~Barter, J.~Jonkman,
and R.~Thedin. The aeroelastic simulations were performed on the HPC cluster
STORM at the University of Oldenburg, funded by the Investment and Development
Bank of Lower Saxony (NBank) and the Ministry of Science and Culture (MWK) of the
State of Lower Saxony within the REACT-EU program (project RE-HPC,
ZW7-85186744), and by the German Federal Ministry for Economic Affairs and Energy
through the project MOUSE (03EE3067A).

\paragraph{Author contributions}
J.F. conceived the study, developed the superstatistical wind field model, performed
the aeroelastic simulations and analyzed the data. A.S. set up the HAWC2 model of the
DTU 10 MW turbine and performed preliminary aeroelastic simulations with an earlier
version of the wind field model. J.L. developed the load-event detection method and excess
analysis. J.M. contributed to the formulation of the second-order statistical quantities and the
interpretation of the results in the context of IEC 61400-1. J.F. wrote the
manuscript with input from all authors. All authors reviewed and approved the final
manuscript.

\paragraph{Competing interests}  We declare that the authors have no competing interests that could be perceived to influence the results or discussion reported in this paper.


\section*{Supplementary material}

# Supplementary Information for: Intermittency of turbulent inflow persists in short-lived wind turbine load extremes


**Jan Friedrich[*1], Janka Lengyel[1], Abdul Syed[2,3], and Jakob Mann[3]**

[1] Carl von Ossietzky Universität Oldenburg, School of Mathematics and Science, Institute of Physics, ForWind – Center for Wind Energy Research, 26129 Oldenburg, Germany
[2] Department of Mechanical Engineering, Clemson University, Clemson, SC 29634, USA
[3] DTU Wind and Energy Systems, Technical University of Denmark, Risø Campus, 4000 Roskilde, Denmark


## Supplementary Note 1: Superstatistical inflow wind fields with preserved second-order statistics

To calculate the longitudinal structure functions of order $n$, we can derive the formula (see[1] for further details)

$$S_n(\tau) = \int \mathrm{d}\xi g(\xi)(n-1)!! \left[S_{2,\xi}(\tau)\right]^{n/2} \tag{S1}$$

from the $n$-point probability density function (9), where we introduced $S_{2,\xi}(\tau) = 2[C_\xi(0) - C_\xi(\tau)]$, where $C_\xi(\tau)$ can be obtained from $C(\tau)$ in Eq. (10) by replacing $\tau \to \tau_\xi(\tau)$ from Eq. (11). In the inertial range, i.e., for $\tau \ll L_u/V_{hub}$, we obtain $S_{2,\xi}(\tau) \sim \tau_\xi(\tau)^{2/3}$ which yields

$$S_n(\tau) \sim \int \mathrm{d}\xi g(\xi) \xi^{\frac{n}{3}\sqrt{\mu \ln \frac{\tilde{T}}{\tau+\tau_\eta}}} \left(\frac{\tilde{T}}{\tau+\tau_\eta}\right)^{n\mu\gamma/3} \tau^{n/3} \; . \tag{S2}$$

Assuming a lognormal distribution for $g(\xi) = \frac{1}{\sqrt{2\pi}\xi} \exp\left(-\frac{\ln^2 \xi}{2}\right)$, we can evaluate the integral and obtain

$$S_n(\tau) \sim \tau^{\frac{n}{3}+\mu\left[\frac{\gamma n}{3}-\frac{n^2}{18}\right]} \; . \tag{S3}$$

The Kolomogorov-Obhoukov model[2,3] fixes the coefficient $\gamma$ at the level of the third-order structure function $S_3(\tau) \sim \tau$ as $\gamma = \frac{1}{2}$. Here, we fix the second-order structure function as $S_2(\tau) \sim \tau^{2/3}$, which yields $\gamma = \frac{1}{3}$.

For coherences, we must treat intermittency corrections differently, as they do not exhibit power-law behavior in $r$. We consider the covariances

$$\mathscr{C}(\tau, r) = \left\langle u(t,y,z)u(t+\tau,y',z') \right\rangle = \int_0^\infty \mathrm{d}f \cos(2\pi f\tau) E(f)\kappa(r,f) \tag{S4}$$

where $r = \sqrt{(y-y')^2 + (z-z')^2}$. A Taylor expansion of the coherences $\kappa(r,f)$ around $r = 0$ yields

$$\kappa(r,f) = \exp\left[-ar\sqrt{\left(\frac{f}{V_{hub}}\right)^2 + \left(\frac{b}{L_c}\right)^2}\right] = 1 - ar\sqrt{\left(\frac{f}{V_{hub}}\right)^2 + \left(\frac{b}{L_c}\right)^2} + \mathscr{O}(r^2) \; . \tag{S5}$$

Replacing the scale $r$ in the coherences $\kappa(r,f)$ with the fluctuating scale $r_\xi(r)$ yields

$$\kappa_\xi(r,f) = 1 - ar_\xi(r)\sqrt{\left(\frac{f}{V_{hub}}\right)^2 + \left(\frac{b}{L_c}\right)^2} \; . \tag{S6}$$

Hence, inserting into Eq. (S4) and demanding that $\int \mathrm{d}\xi g(\xi) Cov_\xi(\tau,r) = Cov(\tau,r)$ yields the condition

$$\int \mathrm{d}\xi g(\xi) ar_\xi(r)\sqrt{\left(\frac{f}{V_{hub}}\right)^2 + \left(\frac{b}{L_c}\right)^2} = ar\sqrt{\left(\frac{f}{V_{hub}}\right)^2 + \left(\frac{b}{L_c}\right)^2} \; , \tag{S7}$$

which for $r_\xi(r) = \xi^{\sqrt{\mu \ln \frac{\tilde{L}}{r_{ij}+\eta}}} \left(\frac{r_{ij}+\eta}{\tilde{L}}\right)^{\mu\gamma} r$ is satisfied by $\gamma = \frac{1}{2}$. It must be stressed that this identity is only accurate to second order in $r$.


[*] Corresponding author: jan.friedrich@uni-oldenburg.de

## Supplementary Note 2: Statistical quantities in the blade reference frame

In this note, we determine statistical quantities in the reference frame of the blade, i.e., we evaluate the velocity field $\mathbf{u}(\mathbf{x})$ along the trajectories $\mathbf{x}(t) = [V_{hub}t, R\cos\Omega t, R\sin\Omega t]$, where $\Omega$ is the rotational frequency of the turbine and $R$ is a distance from the hub. The covariance function reads

$$\mathscr{C}(\Delta x, r) = \int_0^\infty \mathrm{d}f \cos\left(\frac{2\pi f \Delta x}{V_{hub}}\right) E(f)\kappa(r, f) \;. \tag{S8}$$

To determine the correlation function we set $\Delta x = V_{hub}\tau$ and $r = \rho(\tau) = R\left|\sin\left(\frac{\Omega\tau}{2}\right)\right|$

$$C(\tau) = \langle u(\mathbf{x}(t))u(\mathbf{x}(t+\tau))\rangle = \int_0^\infty \mathrm{d}f \cos(2\pi f\tau) \exp\left[-a\rho(\tau)\sqrt{\left(\frac{f}{V_{hub}}\right)^2 + \left(\frac{b}{L_c}\right)^2}\right] \frac{4\sigma_u^2 L_u}{V_{hub}(1+6fL_u/V_{hub})^{5/3}} \;. \tag{S9}$$

The first minimum of $C(\tau)$ can be determined by setting $\frac{\partial}{\partial\tau^*}C(\tau^*) = 0$ and approximating

$$\tau^* = \frac{\pi}{\Omega} + \frac{4\pi V_{\text{hub}}}{aR\Omega^2} \frac{\mathrm{Im}\left\{e^z\left[E_{2/3}(z) - E_{5/3}(z)\right]\right\}}{\mathrm{Re}\left\{e^z\left[E_{2/3}(z) - (1-6c\,\tilde{a})E_{5/3}(z)\right]\right\}}, \tag{S10}$$

where

$$z = \frac{aR}{3L_u} - \frac{\mathrm{i}\,\pi^2 V_{\text{hub}}}{3\,\omega L_u}, \qquad \tilde{a} = \frac{b L_u}{L_c}, \qquad c \approx 0.6 + 0.14\ln(\tilde{a}/0.12), \text{ and } E_p(z) = \int_1^\infty e^{-zt}\,t^{-p}. \tag{S11}$$

Inserting in Eq. (S9) yields

$$C(\tau^*) \approx \frac{2}{3}\sigma_u^2\, e^{-2aRcb/L_c}\, \mathrm{Re}\left[e^z E_{5/3}(z)\right]. \tag{S12}$$

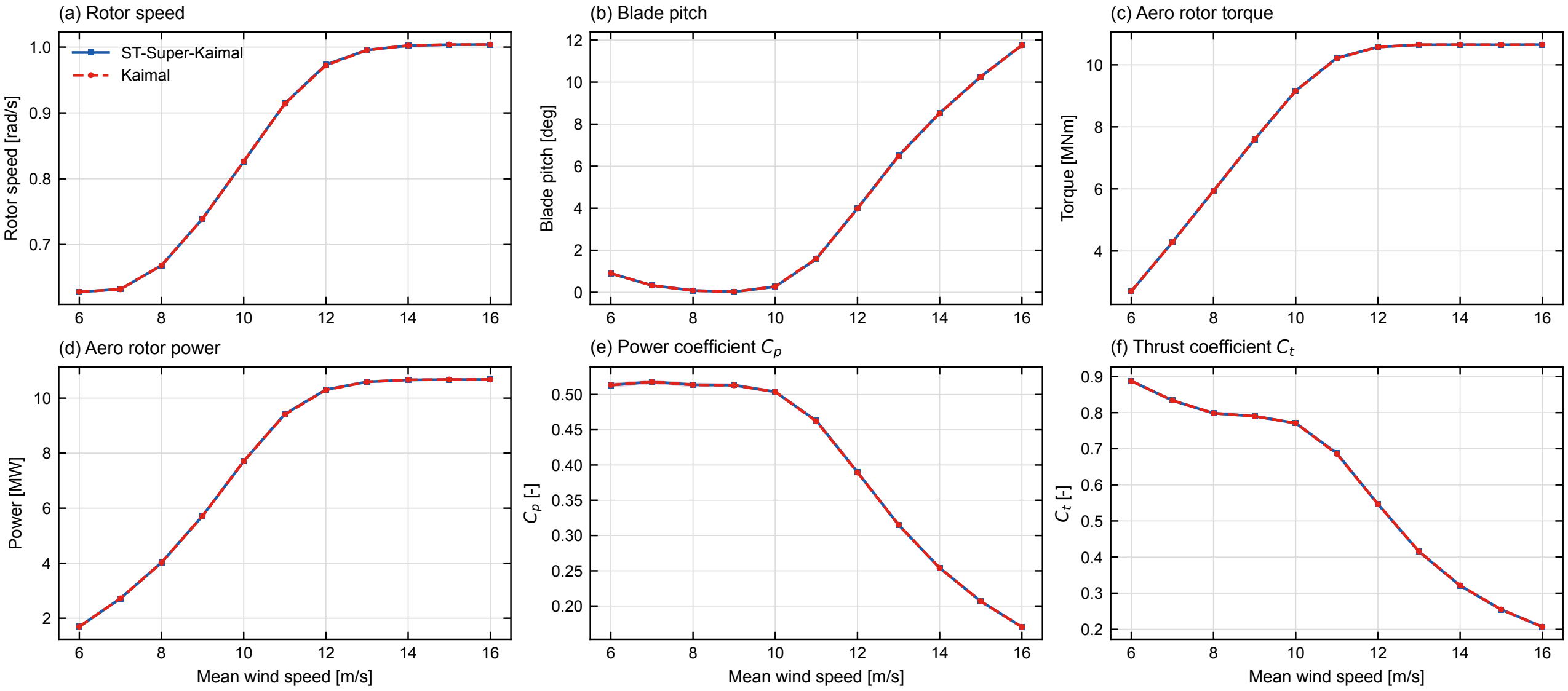


**Figure 1** | Mean operational quantities of the DTU 10 MW reference turbine as a function of mean hub-height wind speed, for ST-Super-Kaimal (blue, solid) and Kaimal (orange, dashed) inflow. (a) Rotor speed, (b) blade pitch angle, (c) aerodynamic rotor torque, (d) aerodynamic rotor power, (e) power coefficient $C_p$, and (f) thrust coefficient $C_t$.

## Supplementary References


1. Friedrich, J., Peinke, J., Pumir, A. & Grauer, R. Explicit construction of joint multipoint statistics in complex systems. *J. Phys. Complexity* **2,** 045006 (Oct. 2021).
2. Kolmogorov, A. N. A refinement of previous hypotheses concerning the local structure of turbulence in a viscous incompressible fluid at high Reynolds number. *J. Fluid Mech.* **13,** 82–85 (1962).
3. Oboukhov, A. M. Some specific features of atmospheric turbulence. *J. Fluid Mech.* **67,** 77–81 (1962).

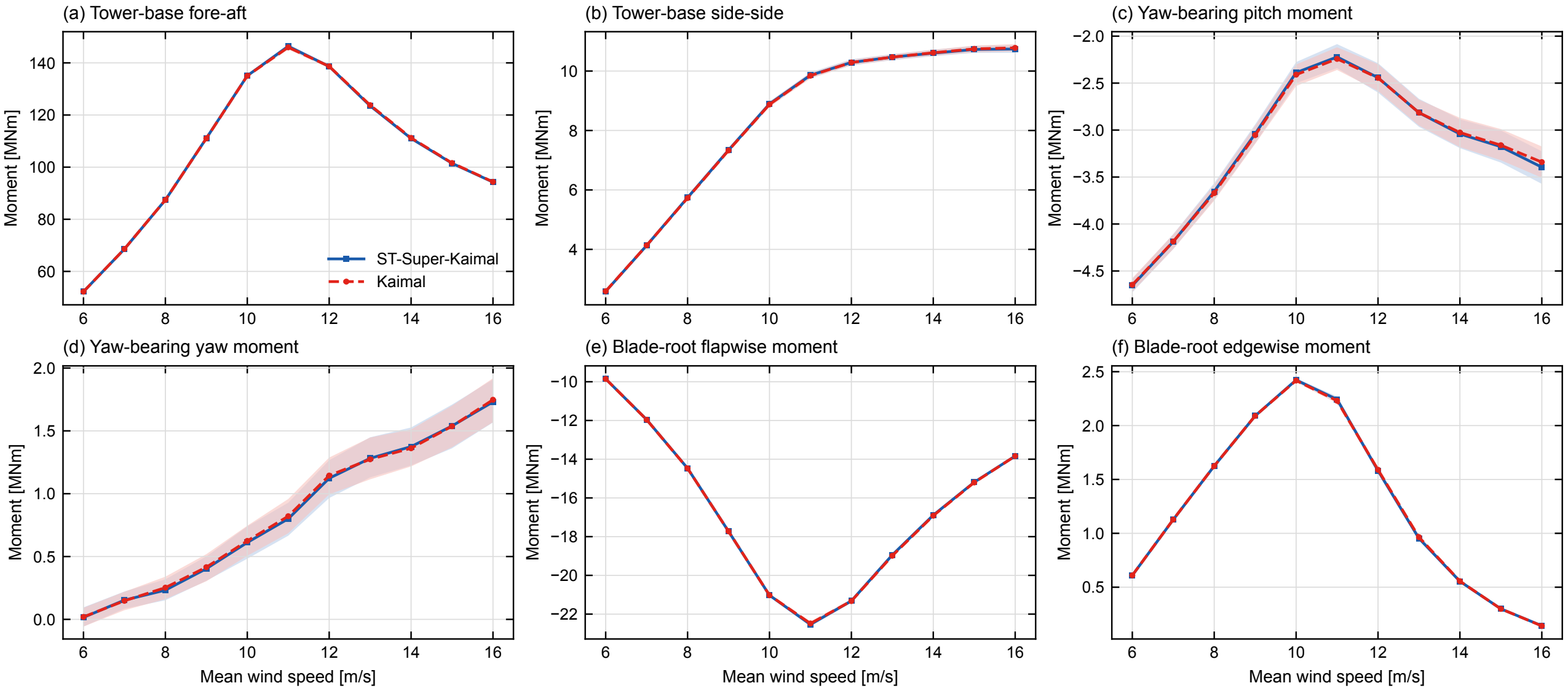


**Figure 2** | Mean structural loads of the DTU 10 MW reference turbine as a function of mean hub-height wind speed, for ST-Super-Kaimal (blue, solid) and Kaimal (orange, dashed) inflow. (a) Tower-base fore-aft and (b) side-side bending moments; (c) yaw-bearing pitch and (d) yaw moments; (e) blade-root flapwise and (f) edgewise bending moments. Markers show the ensemble average over 100 realizations of the 550 s time-mean.

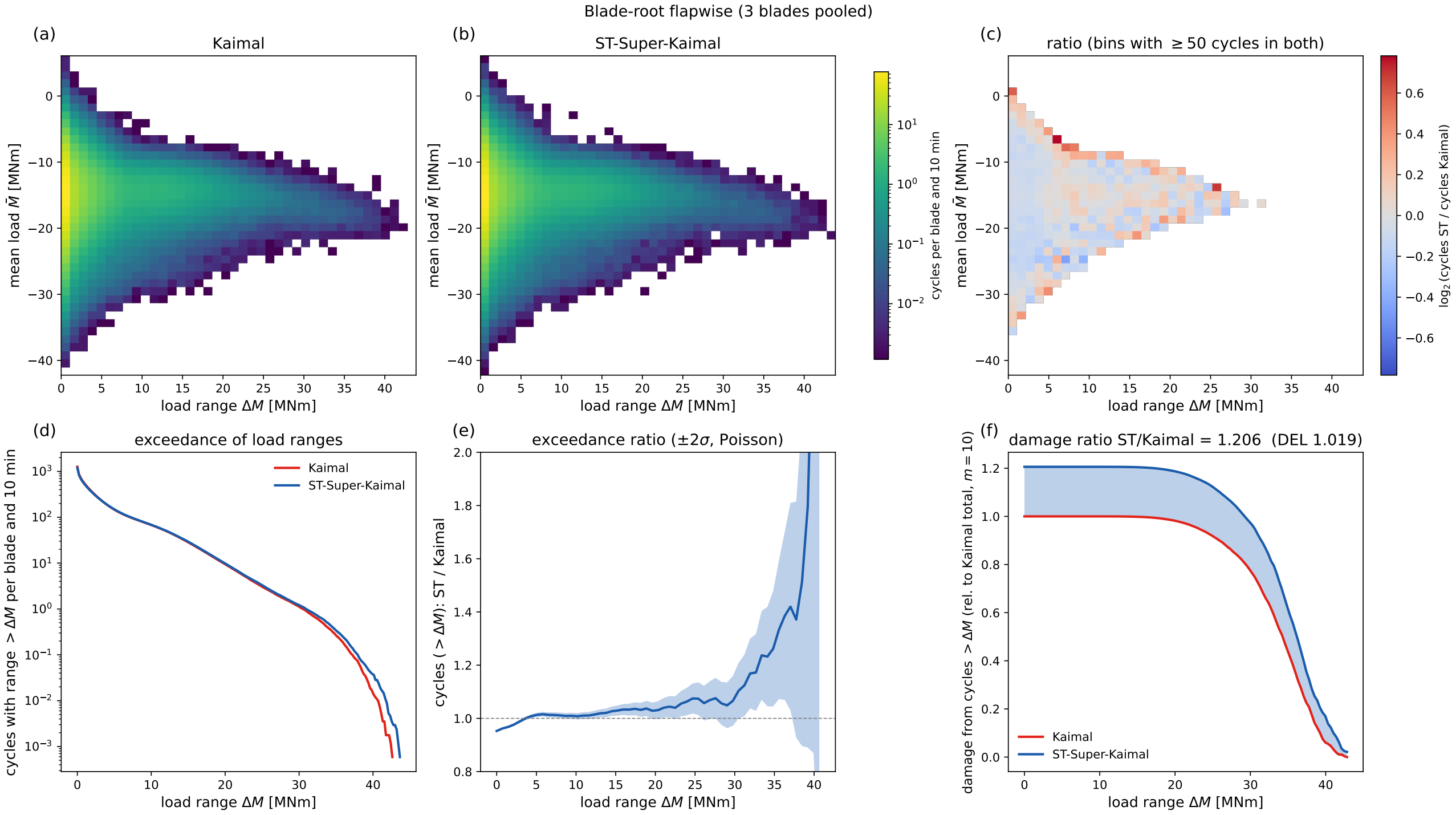


**Figure 3** | Rainflow analysis of the blade-root flapwise moment at $V_{\mathrm{hub}} = 15\,\mathrm{m\,s^{-1}}$ (300 realizations each). (a, b) Rainflow matrices, cycles per 10 min. (c) Ratio of the matrices (bins with $\geq 50$ cycles in both). (d) Number of cycles exceeding a load range $\Delta M$. (e) Ratio of the exceedance curves with $\pm 2\sigma$ Poisson uncertainty. (f) Fatigue damage ($m = 10$) from cycles exceeding $\Delta M$, relative to the total Kaimal damage. Intermittent inflow shifts cycles from small ($\Delta M < 35\,\mathrm{MNm}$) to intermediate and large ranges, increasing the damage by 24.2 %.

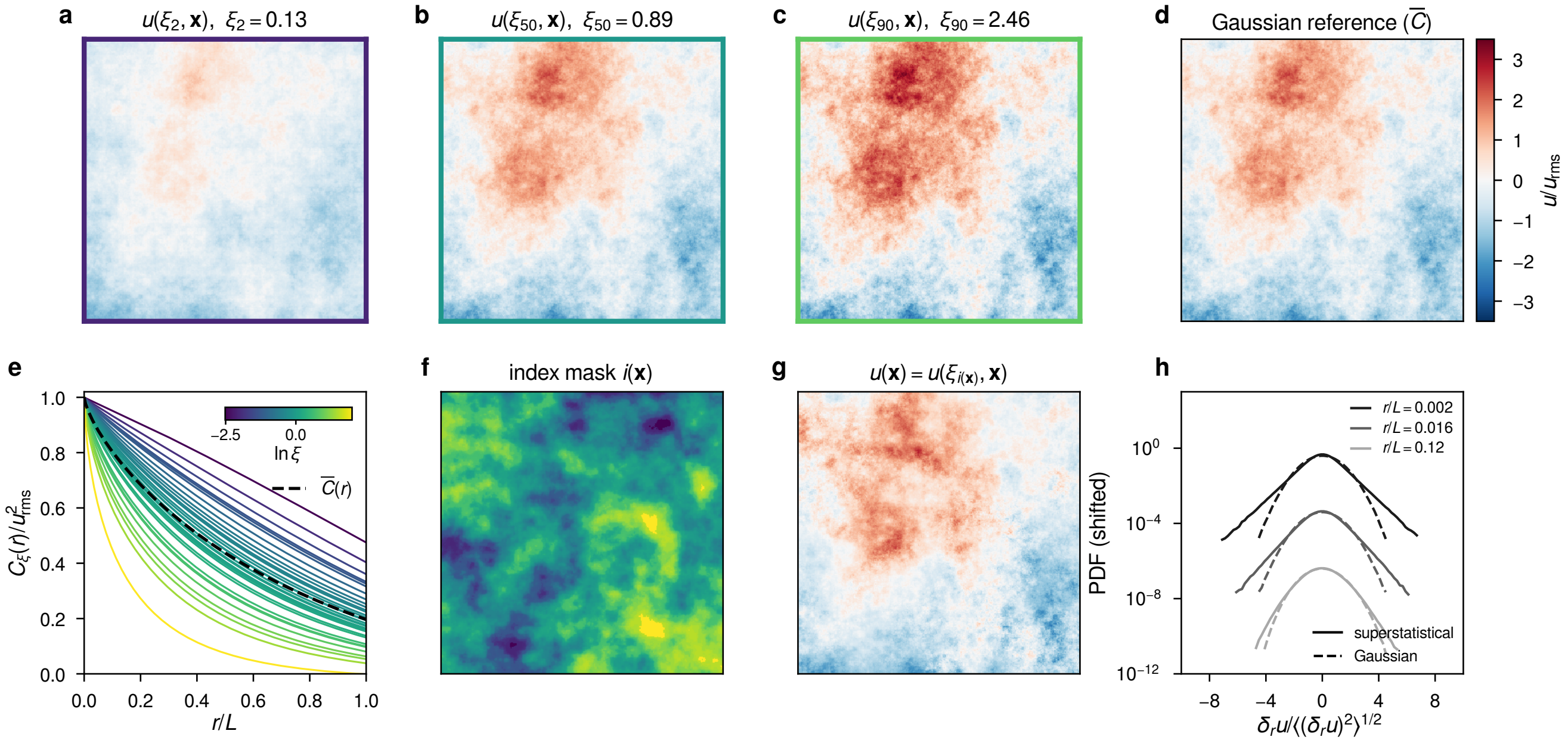


**Figure 4** | Sampling of a superstatistical random field (2D scalar illustration) (a-c), Members $u(\xi_i, \mathbf{x})$ of the Gaussian family, generated from the same noise realization with different covariances (frame color encodes $\ln \xi_i$ as in (e)). (d), Gaussian reference field from the same noise with the mixture-averaged correlation $\overline{C}$. (e) Correlation functions $C_\xi(r)$ colour-coded by $\ln \xi$, with $\overline{C}$ dashed. (f) Index mask $i(\mathbf{x})$, shown as $\ln \xi_{i(\mathbf{x})}$ with the colour scale of (e). (g) Superstatistical field $u(\mathbf{x}) = u(\xi_{i(\mathbf{x})}, \mathbf{x})$. (h) PDFs of standardised velocity increments of **g** (solid) and (d) (dashed) at three separations, shifted vertically. Parameters: $H = 1/3$, $\mu = 0.25$, $N_\xi = 100$; periodic $2048^2$ grid of side $4L$, of which a $0.6L \times 0.6L$ window is shown, so that all separations shown satisfy $r < L$.

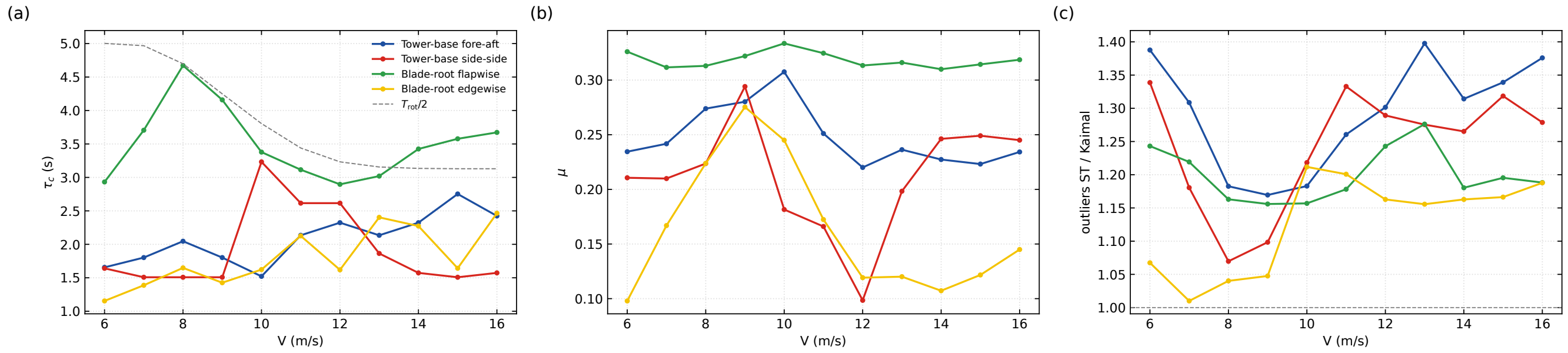


**Figure 5** | Intermittency of the structural response of the DTU 10 MW turbine to ST-Super-Kaimal inflow. (a) Intermittency time scale $\tau_c$, defined as the smallest wavelet period at which the ensemble-averaged flatness of the ST response, $F_{\mathrm{ST}}(\tau)$, agrees with that of the Kaimal response, $F_{\mathrm{K}}(\tau)$, within a relative tolerance of 1 %. The dashed line marks half the rotor period, $T_{\mathrm{rot}}/2$, of the steady-state operating curve. (b) Intermittency coefficient $\mu$, obtained from a fit of $F_{\mathrm{ST}}(\tau)/3 \propto \tau^{-4\mu/9}$ for $\tau < \tau_c$. (c) Ratio of the number of outliers in the ST and Kaimal responses. Outliers are samples of the locally high-pass-filtered signal (signal minus the mean of its neighborhood of total width $\tau_c$) that exceed the mean by more than 3 standard deviations of the filtered ST signal; The same bound is applied to the Kaimal twin. For the blades, the counts of the three blades are summed before forming the ratio. The dashed line marks equal numbers of outliers. All quantities are computed from up to 100 paired 10-min realizations per wind speed.


\end{document}